\documentclass[aps,reprint,superscriptaddress,longbibliography,amsmath,amssymb,prx]{revtex4-2}
\usepackage{graphicx}
\usepackage{xcolor}
\usepackage{upgreek}
\usepackage{dsfont}
\usepackage{comment}
\usepackage{booktabs}

\usepackage[hidelinks]{hyperref}
\usepackage{cleveref}
\usepackage[T1]{fontenc}
\hypersetup{colorlinks=true,linkcolor=blue}

\newcommand{\ket}[1]{\left\vert#1\right\rangle}
\newcommand{\bra}[1]{\left\langle#1\right\vert}

\graphicspath{{../figures/}}
\newcommand\QuTech{QuTech and Kavli Institute of Nanoscience, Delft University of Technology, Delft 2628 CJ, The Netherlands}
\begin{document}
\title{
T center as an optical interface for gate-defined quantum dot spins in silicon}
\author{Tereza Vakhtel}
\altaffiliation[Present address: ]{Alice \& Bob, 49 Bd du G\'en\'eral Martial Valin, 75015 Paris, France}
\affiliation{\QuTech}
\author{Carlos Errando-Herranz}
\affiliation{\QuTech}
\affiliation{Quantum and Computer Engineering Department, Delft University of Technology, Delft 2628 CJ, The Netherlands}
\author{Maximilian Rimbach-Russ}
\email{m.f.russ@tudelft.nl}
\affiliation{\QuTech}
\author{Sofia M. Patomäki}
\email{s.m.patomaki@tudelft.nl}
\affiliation{\QuTech}
\date{\today}
\begin{abstract}
Gate-defined quantum dot spin qubits in silicon lack a native optical interface, making long-range photonic connectivity difficult to realise within the platform itself. Here we study a hybrid T center-quantum-dot system in which an optically addressable T center is exchange-coupled to a nearby gate-defined quantum-dot spin. We quantify the local T center-quantum dot exchange interaction as a function of the electric field perpendicular to the interface and the T center depth below the surface, and determine when the hybrid pair can support exchange-based state transfer under quasi-static charge noise. We also estimate the fidelity of the resulting SWAP operation and show how to calibrate it by optical readout of the T center spin. Our results show that high-fidelity SWAP operations are physically plausible in a constrained regime of strong overlap. Finally, we include a minimal cavity-based photonic protocol as a proof of principle for extending such a local interface toward longer-range entanglement schemes.
\end{abstract}

\maketitle

\section{Introduction}
\begin{figure*}[t]
    \centering
    \includegraphics[width=\textwidth]{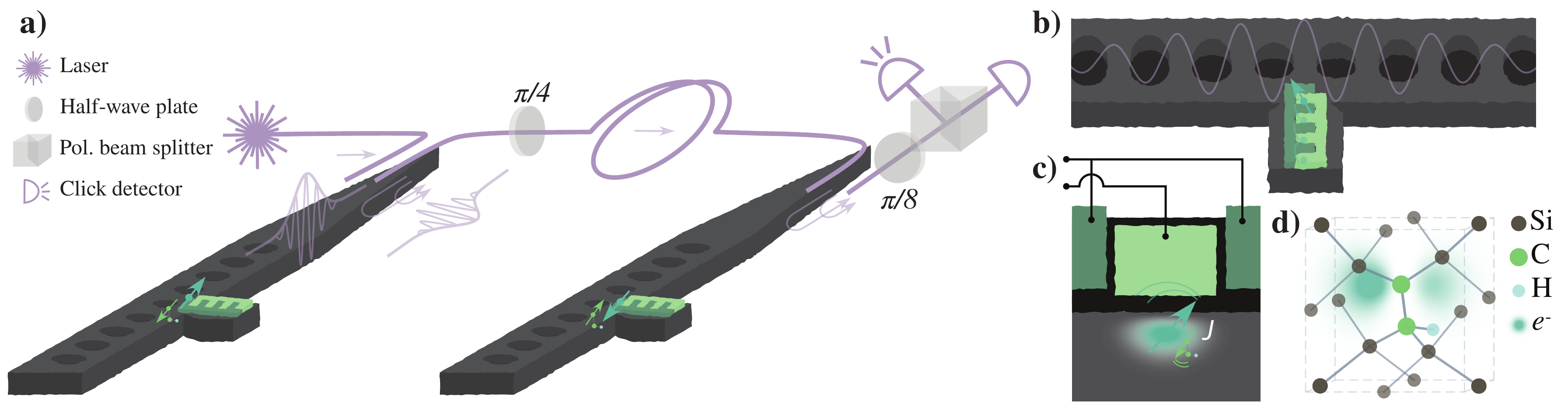}
    \caption{
\textbf{Remote entanglement generation between gate-defined quantum-dot spins.}
\textbf{a)} Two-stage protocol for remote entanglement generation between gate-defined quantum-dot (GDQD) spins (large arrows) via photonic-crystal-cavity-integrated T centers (small arrows with atomic structure). A photon first entangles the two T center spins; local exchange pulses then transfer the entanglement to the GDQD spins. The horizontal polarization couples to the cavity, while the vertical polarization is reflected due to cavity anisotropy.
\textbf{b)} Top view of the cavity-integrated defect-dot-photon interface. A GDQD spin register is defined by an array of metal gates (green shapes) extending close to the cavity mode maximum (lilac oscillations). A selected spin is shuttled toward and away from the cavity region.
\textbf{c)} Side view of the gate stack. Metal gates separated by oxide control the position of the GDQD electron wavefunction (teal blob and spin) relative to the T center (green atomic structure and spin), thereby tuning the local exchange interaction.
\textbf{d)} Atomic structure of the T center. The defect consists of two carbon atoms and one hydrogen atom substituting for a silicon atom. The unpaired electron is mainly localized around one carbon atom in a $2p_z$-like orbital (double-peaked teal blob).
}
    \label{fig:ConceptFigure}
\end{figure*}

Gate-defined quantum dot (GDQD) spin qubits in silicon~\cite{vandersypenQuantumComputingSemiconductor2019,burkard2023semiconductor} already support multiple mechanisms for local and intermediate-range coupling, such as exchange~\cite{veldhorst2015two}, shuttling~\cite{millsShuttlingSingleCharge2019,yonedaCoherentSpinQubit2021,zwerverShuttlingElectronSpin2023,kunne2024spinbus,desmet2025shuttling,matsumotoTwoqubitLogicTeleportation2026}, and superconducting microwave resonators~\cite{borjansResonantMicrowavemediatedInteractions2020,harveycollard2022virtual,dijkema2025iswap}. At the same time, fault-tolerant spin-qubit architectures are still being developed, and the useful set of interconnects will depend on what can be
implemented in devices. Photonic links are a natural candidate for longer-range
connectivity because photons can propagate over kilometer-scale distances in optical fibers. However, gate-defined quantum-dot spin qubits in silicon are not directly
optically active. This is due to silicon's indirect band gap~\cite{awschalom2018quantum} and to the
electrostatic gate voltages used to confine electrons, which also repel holes
and prevent stable exciton formation in the dot~\cite{gao2015coherent}. As a result, connecting gate-defined silicon spin qubits to optical photons requires an additional interface, with microwave-to-optical transduction providing one possible route~\cite{chen2025intermodal}. Our goal here is to entangle two remote GDQD spins using an optical interface provided by a color center.

Here we consider a different route based on the T center in silicon. This defect hosts a spin degree of freedom in its ground-state manifold and an optical transition in the telecom O-band near 1326~nm \cite{clear2024optical,johnston2024cavity,islam2024cavity,higginbottom2022optical}. The protocol is sketched in Fig.~\ref{fig:ConceptFigure} and proceeds in two stages: a photon first entangles the spins of two cavity-integrated T centers, and a local exchange interaction then transfers each T center spin state to a neighbouring gate-defined quantum dot. Here we focus on the second stage, i.e. on the local T center/quantum-dot pair interacting through exchange~\cite{veldhorst2015two,stanoReviewPerformanceMetrics2022,tanttu2024assessment}. The central question is whether this pair can couple strongly enough to support coherent state transfer. The viability of such an interface depends on local energetics, geometry, and wavefunction overlap, and assessing this is nontrivial because the T center is strongly localized ~\cite{dhaliah2022first}, whereas the quantum-dot state is much more extended, confined close to the silicon-silicon oxide interface, and subject to valley oscillations \cite{koiller2002exchange}. Silicon-silicon oxide GDQD spin qubits ~\cite{stanoReviewPerformanceMetrics2022, tanttu2024assessment, steinackerIndustrycompatibleSiliconSpinqubit2025,nicklEightQubitOperation3002025}, optically addressable T centers, and silicon photonic cavity platforms have all been established separately \cite{clear2024optical,johnston2024cavity,higginbottom2022optical}, but the combined T center/quantum-dot interface itself remains poorly characterized.

We organize the paper around the two-stage protocol shown in Fig.~\ref{fig:ConceptFigure}a-c: entanglement is first established between the photon polarization degree of freedom and the T center spin, and is then transferred to a gate-defined quantum-dot spin. In the first stage, the T center interacts optically with the cavity field while the quantum dot remains decoupled. Within a weak-drive treatment with one relevant cavity polarization and off-resonant channels handled perturbatively, we adapt the usual reflection/transmission-based spin-photon protocol from a three-level emitter to an effectively four-level T center defect \cite{duan2004scalable,hu2008giant}. In the second stage, the T center optical transition is detuned from the cavity resonance, while the quantum-dot electron is shuttled toward the defect so that the dynamics is governed by the local defect-dot spin coupling. We use an extended-Hubbard description with phenomenological wavefunctions informed by defect energetics and the symmetry of the T center electron state to estimate the order of magnitude of the exchange interaction and identify the parameter range in which the pair can support a SWAP operation. Given that several microscopic ingredients of the defect-dot interface remain uncertain, this part of the analysis is intended as a feasibility estimate rather than a parameter-free microscopic prediction \cite{dhaliah2022first,clear2024optical}. We then estimate the corresponding gate fidelity, taking into account the charge noise and the Zeeman mismatch that arises because the $g$ factors of the quantum-dot spin and the T center are not identical. Finally, we describe how to calibrate that operation by optical readout of the T center spin.

The photonic protocol considered here is intended only as a proof of principle for how such a local interface could enter a longer-range setting, not as an optimized near-term entanglement scheme. The main result of the paper is therefore a quantitative characterization of the local T center/quantum-dot interface in silicon.

The rest of the paper follows this structure. Section~II treats the photonic stage, Sec.~III the local exchange model and SWAP operation, Sec.~IV the optical calibration of the SWAP operation, Sec.~V the discussion, and Sec.~VI the architectural outlook.

\section{Minimal cavity-based photonic interface}
\label{sec2}
\subsection{Cavity-coupled T center model}

In this section we consider the coupling between a photon polarization qubit and the spin degree of freedom of a T center, in the cavity-integrated geometry sketched in Fig.~\ref{fig:ConceptFigure}a,b. Microscopically, the T center is an acceptor-type impurity consisting of two carbon atoms and one hydrogen atom in a substitutional site in the silicon lattice, with 24 possible ($12$ inequivalent) crystallographic orientations \cite{clear2024optical}. In its neutral charge state, it binds a single electron and is modeled here as an effective four-level system in the presence of a finite magnetic field. The two lowest states form the ground-state manifold and differ by the electron spin. An optical transition near 1326~nm creates an exciton in which the two electrons form a singlet, so that the two upper states, forming the \(TX_0\) manifold, correspond to the two possible projections of the hole spin \cite{clear2024optical}. We therefore write
\begin{equation}
\begin{aligned}
H_T
={}&
\omega_{g\uparrow}\ket{g_\uparrow}\bra{g_\uparrow}
+\omega_{g\downarrow}\ket{g_\downarrow}\bra{g_\downarrow}
\\
&+
\omega_{e\uparrow}\ket{e_\uparrow}\bra{e_\uparrow}
+\omega_{e\downarrow}\ket{e_\downarrow}\bra{e_\downarrow}.
\end{aligned}
\end{equation}
Since the ground- and excited-state $g$ factors differ \cite{bergeron2020silicon}, a magnetic field splits $\omega_{\uparrow\uparrow}$ from $\omega_{\downarrow\downarrow}$, allowing the photon to be resonant with one spin state and detuned from the other.

\begin{figure}[t]
    \centering
    \includegraphics[width=\columnwidth]{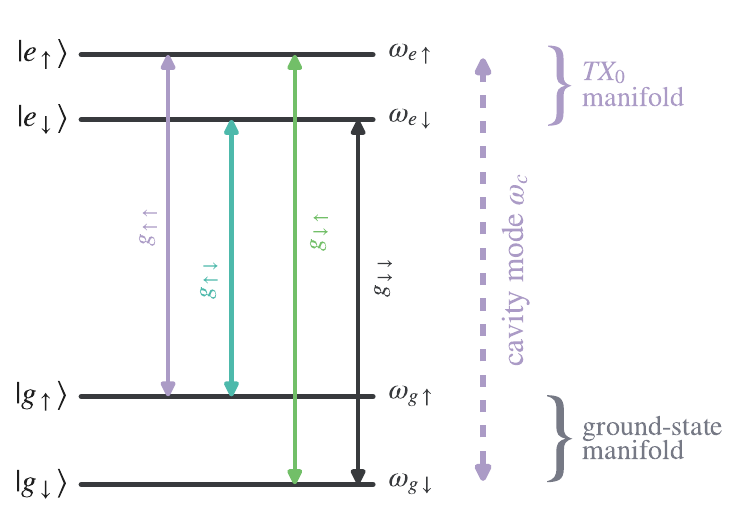}
    \caption{
    \textbf{Energy diagram of the T center}. Four-level model of a cavity-coupled neutral T center in the presence of finite magnetic field. The ground states $\ket{g_\uparrow}$ and $\ket{g_\downarrow}$ are optically coupled to the excited states $\ket{e_\uparrow}$ and $\ket{e_\downarrow}$ in the $TX_0$ manifold by a single linearly polarized cavity mode of frequency $\omega_c$, with transition-dependent couplings $g_{\uparrow\uparrow}$, $g_{\uparrow\downarrow}$, $g_{\downarrow\uparrow}$, and $g_{\downarrow\downarrow}$.
    }
    \label{fig:TcenterCavityLevels}
\end{figure}

The two linear polarizations of the cavity have very different resonance frequencies, so it is sufficient to retain a single linearly polarized mode $a$ near the excitonic transition, whose polarization we label $H$. The orthogonal polarization $V$ has no cavity mode near this frequency and is returned to the fiber without interacting with the cavity, acquiring a spin-independent phase that we set to zero by convention. This is the regime relevant to recent cavity-coupled T center devices \cite{johnston2024cavity,islam2024cavity,komza2025multiplexed}. The cavity Hamiltonian is
\begin{equation}\label{eq:Hcav}
H_{\mathrm{cav}}=\omega_c\,a^\dagger a.
\end{equation}
The cavity mode couples to all four optical transitions of the T center, so that the cavity-T center interaction reads
\begin{equation}
\begin{split}
H_{\mathrm{int}}
=
\frac{1}{2}\Big(
&g_{\uparrow\uparrow}\ket{e_\uparrow}\bra{g_\uparrow}
+
g_{\uparrow\downarrow}\ket{e_\downarrow}\bra{g_\uparrow}
\\
&+
g_{\downarrow\uparrow}\ket{e_\uparrow}\bra{g_\downarrow}
+
g_{\downarrow\downarrow}\ket{e_\downarrow}\bra{g_\downarrow}
\Big)a
+\mathrm{H.c.}
\end{split}
\label{eq:H_cavity_T_center}
\end{equation}
A schematic of the T center level structure and optical transition couplings \(g_{ss'}\) is shown in Fig.~\ref{fig:TcenterCavityLevels}.

The cavity is in turn coupled to a one-dimensional optical channel described by two bosonic fields, \(b_H(x)\) and \(b_V(x)\), corresponding to two orthogonal linear polarizations. Their free propagation is governed by
\begin{equation}
H_{\mathrm{wg}}
=
\sum_{\mu=H,V}\int_{-\infty}^{\infty} dx\;
b_\mu^\dagger(x)\left(-iv_\mu \partial_x\right)b_\mu(x),
\label{eq:Hwg}
\end{equation}
with equal-time commutation relations
\begin{equation}
\left[b_\mu(x),b_\nu^\dagger(x')\right]=\delta_{\mu\nu}\delta(x-x').
\end{equation}

The cavity-waveguide coupling is therefore
\begin{equation}
H_{\mathrm{cav\text{-}wg}}
=
\sum_{\mu=H,V}
\left[
\lambda_\mu\, b_\mu(0)\,a^\dagger
+
\lambda_\mu^*\, a\, b_\mu^\dagger(0)
\right],
\qquad
\lambda_V\simeq 0.
\label{eq:Hcavwg}
\end{equation}

Although Fig.~\ref{fig:ConceptFigure} depicts a semi-infinite fiber with bidirectional propagation, it is convenient to map the problem to a chiral field on the infinite line. In this representation, the fields at \(x<0\) and \(x>0\) correspond to incoming and outgoing waves, respectively, so that the reflected field in the original geometry is described as a transmitted field in the unfolded one-dimensional model.

The Heisenberg equations of motion then give the standard input-output relation (see Appendix~\ref{app:transmission}):
\begin{equation}
b_\mu(x>0,t)
=
b_\mu\!\left(0^{-},\,t-\frac{x}{v_\mu}\right)
-\frac{i\lambda_\mu^*}{v_\mu}\,
a\!\left(t-\frac{x}{v_\mu}\right).
\end{equation}

\subsection{Spin-photon gate from spin-dependent transmission}

We first introduce the notation and explain the idea of the spin-photon gate in the cavity-coupled geometry shown in Fig.~\ref{fig:ConceptFigure}. A photon is sent through the transmission line toward the cavity containing the T center. The key point is that the optical phase acquired by the photon depends on both its polarization and the spin state of the T center. 
The polarization dependence arises because only the $H$ component has a cavity mode near the T center transition, while the $V$ component is returned unaffected. The spin dependence does not require the cavity linewidth to resolve the spin splittings, which is generally not the case. The photon is tuned to the cavity resonance, and so is one transition out of $\ket{g_\uparrow}$. For $\ket{g_\uparrow}$ this transition keeps the photon from entering the cavity; for $\ket{g_\downarrow}$ all transitions are detuned and the photon enters an almost bare cavity on resonance. The two spin states therefore imprint different phases on the $H$ component.

In the ideal limit, these phases differ by \(\pi\), which realizes a controlled phase gate between the photonic qubit and the T center spin, and thereby entangles them \cite{duan2004scalable,hu2008giant}. The resulting construction can be viewed as a transmission-based implementation of the same idea, adapted here to an effective four-level description of the T center.

The photon qubit is encoded in the linear-polarization basis,
\begin{align}
\ket{\psi_{\mathrm{ph}}}=\alpha_H\ket{H}+\alpha_V\ket{V},
\end{align}
while the T center spin qubit is encoded in the ground-state manifold,
\begin{align}
\ket{\psi_T}=c_\uparrow \ket{g_\uparrow}+c_\downarrow \ket{g_\downarrow}.
\end{align}

We denote the corresponding transmission-based operation by (which is in general a non-unitary operator)
\begin{align}
U_{\mathrm{ph}}
=
\left(t_{\uparrow}\Pi_{\uparrow}+t_{\downarrow}\Pi_{\downarrow}\right)\otimes \Pi_H
+\mathds{1}\otimes \Pi_V,
\label{eq:Uph_main}
\end{align}
where \(\Pi_{\uparrow}=\ket{g_\uparrow}\bra{g_\uparrow}\), \(\Pi_{\downarrow}=\ket{g_\downarrow}\bra{g_\downarrow}\), and \(\Pi_H\), \(\Pi_V\) project onto the two photon polarizations. Here \(t_\uparrow\) and \(t_\downarrow\) are the transmission coefficients for an \(H\)-polarized photon conditioned on the T center being in \(\ket{g_\uparrow}\) or \(\ket{g_\downarrow}\), respectively. 
\subsection{Spin-dependent transmission coefficients}
\label{sec:spin_dependent_transmission_coefficients}
For the polarization channel that couples to the cavity, we now derive the transmission coefficients conditioned on the initial T center spin state. The photon frequency is tuned near a transition out of \(\ket{g_\uparrow}\), while the transitions out of \(\ket{g_\downarrow}\) are far detuned. Thus, an initial \(\ket{g_\uparrow}\) state gives a resonantly dressed cavity response, whereas an initial \(\ket{g_\downarrow}\) state only virtually dresses the cavity.

For a monochromatic input field \(\langle b_\mu(0^-,t)\rangle=\beta e^{-i\omega t}/\sqrt{v_\mu}\), we define the transmission coefficient as
\begin{equation}
\mathcal{T}_\mu(\omega)\equiv
\frac{\langle b_\mu(0^+,t)\rangle}
{\langle b_\mu(0^-,t)\rangle}.
\end{equation}
We work in the linear-response regime, keeping only terms linear in the drive amplitude \(\beta\). In this regime, the cavity amplitude and the optical coherences between the initially occupied ground state and the optically excited states are \(O(\beta)\). Other populations and coherences generated by the drive are \(O(|\beta|^2)\); their contributions to the coherence equations are therefore neglected. The explicit order counting is given in Appendix~\ref{app:transmission}.

The cavity leakage rate into the coupled waveguide polarization is \(\kappa_H\equiv |\lambda_H|^2/v_H\). To account for photon loss into channels other than the monitored waveguide mode, we also include a parasitic cavity decay rate \(\kappa_{\mathrm{loss}}\), and define the total amplitude damping rate entering the cavity response as \(\kappa\equiv \kappa_{\mathrm{loss}}+\kappa_H/2\). For the optical transitions, we introduce the detunings \(\Delta_{ss'}\equiv \omega-\omega_{ss'}\), where \(\omega_{ss'}\) is the transition frequency from \(\ket{g_s}\) to \(\ket{e_{s'}}\) (see Fig. \ref{fig:TcenterCavityLevels}), and the cavity detuning \(\Delta_c\equiv \omega-\omega_c\). The linewidths of the corresponding optical transitions are denoted by \(\gamma_{ss'}\). We further write the optical coherences as \(s_{ss'}\equiv \langle \ket{g_s}\!\bra{e_{s'}}\rangle\) and the cavity amplitude as \(\alpha\equiv \langle a\rangle\).

For initial \(\ket{g_\uparrow}\), the relevant variables are \(x_\uparrow=(\alpha,s_{\uparrow\uparrow},s_{\uparrow\downarrow})^T\). For initial \(\ket{g_\downarrow}\), they are \(x_\downarrow=(\alpha,s_{\downarrow\downarrow},s_{\downarrow\uparrow})^T\). In both cases, one first solves the steady-state equations for the cavity amplitude and the relevant optical coherences, collected into the vector \(x_s\), and then substitutes the resulting cavity amplitude into the input-output relation
\(\langle b_H(0^+,t)\rangle=\langle b_H(0^-,t)\rangle-(i\lambda_H^*/v_H)\langle a(t)\rangle\).
The steady-state problem takes the form
\(M_s(\omega)x_s=(-\sqrt{\kappa_H}\,\beta,0,0)^T\), with
\(s=\uparrow,\downarrow\). The corresponding spin-conditioned
\(H\)-channel transmission coefficient is
\begin{equation}
t_H^{(s)}(\omega)=1+\kappa_H\left[M_s^{-1}(\omega)\right]_{11}.
\end{equation}
The full derivation is given in Appendix~\ref{app:transmission}.

In the steady-state equations each optical coherence \(s_{ss'}\) is driven only by \(\alpha\), so it can be expressed through \(\alpha\) and substituted back. This gives a closed equation for \(\alpha\) in which every transition contributes a term \(|g_{ss'}|^2/\bigl[4(i\Delta_{ss'}-\gamma_{ss'})\bigr]\). We keep the near-resonant transition explicitly and collect the off-resonant ones into a self-energy \(\Sigma_s(\omega)\).

For initial \(\ket{g_\uparrow}\), the off-resonant spin-flip channel gives
\begin{equation}
\Sigma_\uparrow(\omega)=\frac{|g_{\uparrow\downarrow}|^2}{4(i\Delta_{\uparrow\downarrow}-\gamma_{\uparrow\downarrow})},
\end{equation}
so that
\begin{equation}
t_H^{(\uparrow)}(\omega)
=
1-
\frac{
\kappa_H\left(-i\Delta_{\uparrow\uparrow}+\gamma_{\uparrow\uparrow}\right)
}{
\left(i\Delta_c-\kappa+\Sigma_\uparrow\right)
\left(i\Delta_{\uparrow\uparrow}-\gamma_{\uparrow\uparrow}\right)
+\dfrac{|g_{\uparrow\uparrow}|^2}{4}
}.
\label{eq:tH_up_main}
\end{equation}

For initial \(\ket{g_\downarrow}\), both transitions are off resonant and enter the self-energy,
\begin{equation}
\Sigma_\downarrow(\omega)
=
\frac{|g_{\downarrow\downarrow}|^2}{4(i\Delta_{\downarrow\downarrow}-\gamma_{\downarrow\downarrow})}
+
\frac{|g_{\downarrow\uparrow}|^2}{4(i\Delta_{\downarrow\uparrow}-\gamma_{\downarrow\uparrow})},
\end{equation}
and
\begin{equation}
t_H^{(\downarrow)}(\omega)
=
\frac{
i\Delta_c+\Sigma_\downarrow-\kappa_{\mathrm{loss}}+\dfrac{\kappa_H}{2}
}{
i\Delta_c+\Sigma_\downarrow-\kappa_{\mathrm{loss}}-\dfrac{\kappa_H}{2}
}.
\label{eq:tH_down_main}
\end{equation}

In the ideal limit, Eqs.~\eqref{eq:tH_up_main} and \eqref{eq:tH_down_main} reduce to the standard reflection-based controlled phase gate mechanism \cite{duan2004scalable}. We evaluate both responses for a photon resonant with the transition \(\ket{g_\uparrow}\leftrightarrow\ket{e_\uparrow}\), which lies within the cavity linewidth, \(|\omega_{\uparrow\uparrow}-\omega_c|\ll\kappa\). For initial \(\ket{g_\uparrow}\), the resonant transition keeps the photon out of the cavity if \(|g_{\uparrow\uparrow}|^2\gg4\kappa\gamma_{\uparrow\uparrow}\), and the transmitted field acquires a phase close to \(0\). For initial \(\ket{g_\downarrow}\), all optical transitions are detuned, so the photon enters an almost bare cavity on resonance and acquires a phase close to \(\pi\). This phase contrast between \(t_H^{(\uparrow)}\) and \(t_H^{(\downarrow)}\) is the basis of the gate introduced above. The self-energies \(\Sigma_\uparrow(\omega)\) and \(\Sigma_\downarrow(\omega)\) describe the effect of the virtual off-resonant transitions: they shift the resonance condition and change the linewidth. In this sense, the mechanism remains the standard reflection-based controlled phase gate, while the effective four-level structure of the T center enters mainly through these self-energy corrections.

\subsection{Minimal heralded entanglement protocol}
\label{sec3}

We now consider a minimal protocol in which a single photon interacts sequentially with two T centers and is then measured in a chosen polarization basis. A useful feature of this polarization encoding is that photon loss is registered as the absence of a detection event, indicating a failed entanglement attempt after which the system must be reinitialized \footnote{Photon loss occurs mostly at photonic or fiber interfaces, while loss in a typical telecom fiber is less than 0.4 dB/km and 0.1-1 dB/cm in a waveguide~\cite{wilmart2020complete} in the O-band. Polarization drift can be compensated~\cite{hofmann2012heralded}}. For the protocol below we use the shorthand
\begin{equation}
    t_s \equiv t_H^{(s)}(\omega_{\rm in}), \qquad s=\uparrow,\downarrow ,
\end{equation}
where \(t_H^{(s)}(\omega)\) is defined in Eqs.~\eqref{eq:tH_up_main}
and~\eqref{eq:tH_down_main}. Here \(\omega_{\rm in}\) denotes the photon
frequency. 

Each T center is initialized in
$
\ket{i}=\frac{\ket{\uparrow}+\ket{\downarrow}}{\sqrt{2}},
$
while the photon is prepared in
$
\frac{\ket{H}+\ket{V}}{\sqrt{2}}.
$
The photon interacts with the first T center, then passes through a half-wave plate implementing \(U_{\mathrm{HWP}}(\pi/4)\), which exchanges \(\ket{H}\leftrightarrow\ket{V}\), and finally interacts with the second T center.

Assuming identical cavity-T center systems, the state before the final photon measurement is
\begin{align}
\ket{f}
=
U_{\mathrm{ph},2}\,
U_{\mathrm{HWP}}(\pi/4)\,
U_{\mathrm{ph},1}
\ket{i}_1\otimes \ket{i}_2\otimes \frac{\ket{H}+\ket{V}}{\sqrt{2}},
\end{align}
where \(U_{\mathrm{ph},i}\) is given by Eq.~\eqref{eq:Uph_main}. Evaluating this expression gives
\begin{align}
\ket{f}
=
\frac{1}{2\sqrt{2}}
\Big[
    &\left(t_{\uparrow}\ket{\uparrow}_1+t_{\downarrow}\ket{\downarrow}_1\right)
    \left(\ket{\uparrow}_2+\ket{\downarrow}_2\right)\ket{V}
    \nonumber\\
    +\;&
    \left(t_{\uparrow}\ket{\uparrow}_2+t_{\downarrow}\ket{\downarrow}_2\right)
    \left(\ket{\uparrow}_1+\ket{\downarrow}_1\right)\ket{H}
\Big].
\label{eq:twoT_final_state_before_measurement}
\end{align}
The photon is then measured in the diagonal linear-polarization basis, \(\ket{D,A}=(\ket{H}\pm\ket{V})/\sqrt{2}\).
For the antisymmetric outcome \(\ket{A}\), the two-spin state is projected onto
$
\ket{\Psi^-}
=
\frac{1}{\sqrt{2}}
\left(
\ket{\uparrow}_1\ket{\downarrow}_2
-
\ket{\downarrow}_1\ket{\uparrow}_2
\right)
$
with unit fidelity and success probability
\begin{align}
P_A=\frac{|t_{\downarrow}-t_{\uparrow}|^2}{8}.
\label{eq:success_PA}
\end{align}
The unit fidelity is an artifact of the simplifying assumption that the two cavity-T center systems are identical, so that they are described by the same transmission coefficients \(t_\uparrow\) and \(t_\downarrow\).
The corresponding expressions for the complementary outcome \(\ket{D}\) are given in Appendix~\ref{app:two_tcenter_protocol}. The HWP makes the final photon measurement compare the spin-dependent responses of the first and second T center, so that imperfect transmission \((|t_{\uparrow,\downarrow}|<1)\) mainly reduces the success probability rather than the fidelity of the \(\ket{\Psi^-}\) outcome.

As follows from Eq.~\eqref{eq:success_PA}, the protocol yields an appreciable success probability only when the cavity-induced contrast between the two spin-conditioned transmission coefficients is sufficiently large, which in the present setting requires \(\kappa_H |g_{\uparrow\uparrow}|^2/\bigl[\kappa\!\left(4\kappa\gamma_{\uparrow\uparrow}+|g_{\uparrow\uparrow}|^2\right)\bigr]\) not to be too small compared to 1. This requirement is closely related to the usual cooperativity scale, \(\mathcal{C}\sim g_{\uparrow\uparrow}^2/(4\kappa\gamma_{\uparrow\uparrow})\).

Using the cavity quality factor estimate discussed in Appendix~\ref{sec:quality_factor_estimation}, we find that metal gate absorption gives \(Q_{\rm abs}\simeq 3 \times 10^4\) for the present gate layout with planar vias shown in Fig.~\ref{fig:ConceptFigure} and \(Q_{\rm abs}\simeq 10^5\) for a gate layout with vertical vias and larger oxide spacing. These values are comparable to or larger than quality factors currently reported for implanted silicon color center cavities. However, using experimentally observed T center optical linewidths gives only \(\mathcal{C} \sim 10^{-3}\). These values are well below the regime in which the present transmission-based protocol would yield an appreciable postselection probability. The protocol should therefore be viewed only as a minimal illustration of how spin-dependent cavity transmission can generate remote spin entanglement. In practice, more favorable approaches may include two-photon-interference protocols of the Barrett-Kok type~\cite{barrett2005efficient,bernien2013heralded}, single-photon heralding schemes~\cite{humphreys2018deterministic,stolk2024metropolitan}, or protocols developed specifically for T centers~\cite{photonic2024distributed,taherizadegan2025feasibility}.

\section{Spin exchange between a T center and a gate-defined quantum dot}
\label{sec4}

After entanglement has been generated between two T centers, it can be transferred to gate-defined quantum dot (GDQD) spins by coupling each T center spin to a nearby QD electron and applying a local exchange pulse. In the proposed geometry, this local coupling is controlled by shuttling the QD electron laterally toward the T center, thereby increasing the dot-defect orbital overlap and the corresponding exchange interaction. During this exchange step, all T center optical transitions are detuned from the cavity resonance so that the defect is decoupled from the photonic interface.

To estimate the achievable exchange and the associated gate times, we consider an idealized geometry in which the QD electron is laterally aligned with the T center. The defect is located at a depth \(z_T\) below the \(\mathrm{Si/SiO_2}\) interface, while the QD electron is confined near the interface by the gate-defined vertical potential (see Fig. \ref{fig:hubbard_energy_schematic}). We then compute the effective exchange \(J(F,z_T)\) as a function of the perpendicular electric field \(F\) and defect depth \(z_T\), and identify the regime where the hybrid pair can support a high-fidelity SWAP operation under quasi-static exchange noise and Zeeman mismatch.

\subsection{Extended Hubbard model from phenomenological wavefunctions}

\begin{figure*}[t]
    \centering
    \includegraphics[width=\textwidth]{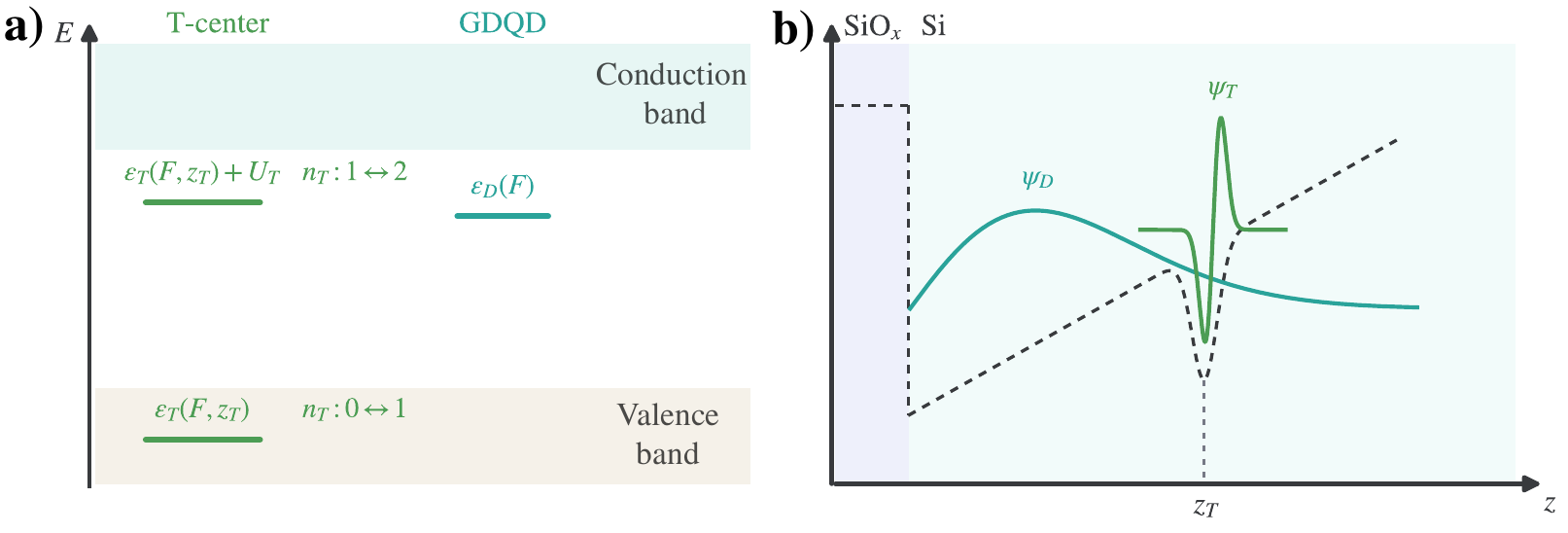}
    \caption{
    \textbf{Band diagram and wavefunctions of the GDQD-T center system.}
    \textbf{a)} Schematic energies entering the effective
    T center-GDQD Hubbard description. The shaded regions denote the bulk
    silicon valence- and conduction-band continua at their bulk reference
    values; field-induced band bending is not shown. In the T center sector,
    the plotted levels are the first and second charge addition energies:
    \(\epsilon_T(F,z_T)\) for \(n_T:0 \leftrightarrow 1\), and
    \(\epsilon_T(F,z_T)+U_T\) for \(n_T:1\leftrightarrow 2\). The GDQD level
    \(\epsilon_D(F)\) is the single-particle dot energy. The bare
    \((1,1)\leftrightarrow(2,0)\) charge-transition condition is
    \(\epsilon_T(F,z_T)+U_T=\epsilon_D(F)+U_{DT}\). Here \((n_T,n_D)\) labels the charge sector, with \(n_T\) and \(n_D\) the electron occupations of the T center and GDQD, respectively; \(n_T=1\) corresponds to the neutral T center.
    \textbf{b)} Schematic real space picture along \(z\), showing the
    SiO\(_2\)/Si interface, the field induced confinement profile including the
    localized T center potential (dashed black line). The corresponding GDQD and T center
    wavefunctions, \(\psi_D\) and \(\psi_T\), are shown for a T center located
    at depth \(z_T\). The diagrams are not to scale.
    }
    \label{fig:hubbard_energy_schematic}
\end{figure*}
We model the T center-GDQD spin qubit system using the following extended Hubbard Hamiltonian:
\begin{align}
H &= \epsilon_T n_T +\epsilon_D n_D
+ U_D\, n_{D\uparrow} n_{D\downarrow}
+ U_T\, n_{T\uparrow} n_{T\downarrow} \notag\\
&\quad
+ U_{DT}\, n_D n_T 
- t \sum_{\sigma}
\left( d^{\dagger}_{\sigma} p_{\sigma} + p^{\dagger}_{\sigma} d_{\sigma} \right).
\label{eq:Hubbard}
\end{align}
Here $d_\sigma$ and $p_\sigma$ denote electron annihilation operators on the QD and T center sites, respectively; $\epsilon_T$ and $\epsilon_D$ are the single-particle energies of the relevant T center orbital and QD orbital; $U_D$ and $U_T$ are the on-site charging energies; $U_{DT}$ is the inter-site Coulomb interaction; and $t$ is the tunnelling amplitude. The T center onsite parameters are fixed from the density functional theory (DFT) charge transition levels $\mu_1$ and $\mu_2$ reported in Ref.~\cite{dhaliah2022first}. 
Using the single-orbital model
\[
H_T=(\epsilon_{T,b}-\mu)\,n_T+U_T\,n_{T\uparrow}n_{T\downarrow},
\]
the first addition energy is $\mu_1=\epsilon_{T,b}$ and the second is $\mu_2=\epsilon_{T,b}+U_T$, so that
\[
\epsilon_{T,b}=\mu_1,\qquad U_T=\mu_2-\mu_1.
\]
The relation between these addition energies and the levels entering the
effective Hubbard description is summarized schematically in
Fig.~\ref{fig:hubbard_energy_schematic}.
In the device, the T center level entering Eq.~\eqref{eq:Hubbard} is shifted
by the perpendicular electric field (Fig. \ref{fig:hubbard_energy_schematic}), and we therefore use a field- and
depth-dependent orbital energy $\epsilon_T(F,z_T)$, while keeping $U_T$
fixed to its DFT value.

We label the charge sectors as $(n_T,n_D)$, where $n_T=1$ corresponds to the neutral T center. 
In the DFT input used here, $\mu_2$ lies slightly below the conduction band minimum (CBM), while the GDQD orbital is also close to the CBM. As a result, the relevant two-electron sector lies near the $(2,0)\leftrightarrow(1,1)$ charge-transition boundary in the reasonable $(F,z_T)$ parameter space. 
We note that the assumed DFT value $\mu_{2} = -44$ meV with respect to the CBM is known to be inconsistent with experiment. Here, $\mu_{2} = E_{\mathrm{ZPL}} + E_B$ for the zero-phonon line transition energy $E_{\mathrm{ZPL}}$ and hole binding energy $E_B$. The latter is constrained in the range from $23$ to $35$ meV by temperature and spectroscopic measurements~\cite{bergeron2020silicon}, which would imply $\mu_{2}$ in the range of $-200$ to $-220$ meV below CBM. The deeper the T center $(1)-(2)$ charge transition lies, the larger is the spatial and electric field parameter space where $(2,0)$ is the ground state.

For modeling the defect wavefunction, we assume that the unpaired electron of the T center is predominantly localized on the carbon atom not bonded to hydrogen. We therefore approximate the defect orbital by a carbon-centered hydrogenic \(2p_z\) orbital with an effective charge \(Z_{\mathrm{eff}}\). We fix \(Z_{\mathrm{eff}}\) by fitting the electron density profile calculated using DFT~\cite{zhu2026private} along the local \(z\) axis through the dominant pair of lobes, which gives \(Z_{\mathrm{eff}}=2.58\). The larger effective spatial extent compared to a bare carbon orbital can be interpreted as accounting for partial weight on the second carbon and neighboring silicon atoms.
The ansatz we use therefore is:

\begin{equation}
\psi_T(\mathbf r)
= 
\sqrt{\frac{Z_{\rm eff}^5}{2^5a_0^3\pi}}\frac{(z-z_T)}{a_0}
e^{-\frac{Z_{\rm eff}}{2a_0}\sqrt{\rho^2+(z-z_T)^2}},
\end{equation}
where $a_0=0.0529~\mathrm{nm}$ is the Bohr radius and $\rho=\sqrt{x^2+y^2}$. We remark that the considered T center orientation doesn't correspond to any of the $12$ inequivalent orientations. The modeled orientation was chosen to simplify the analysis. We expect the overlap $s_0$ and hence the tunnel coupling to scale down by an orientation-dependent geometric factor. The reduction is strong for one-third of the orientations, and $1/\sqrt{2}$ for two-thirds of the orientations. The typical tunnel coupling therefore remains of the same order of magnitude.  
The QD electron wavefunction is represented in an effective-mass envelope approximation:
\begin{equation}\label{sqwf}
\psi_D(\mathbf{r}) = \Phi(\rho)\chi_F (z)\sqrt{2}\cos\big(k_0 z+\alpha_{v}\big).
\end{equation}
Here $\Phi(\rho)$ is a lateral Gaussian envelope and $\chi_F(z)$ is the vertical confinement envelope (Airy-like for a triangular well); together they form the slowly varying envelope part. The factor $\cos\big(k_0 z+\alpha_{v}\big)$ accounts for valley interference, where $k_0$ is the Si valley wavevector and $\alpha_{v}$ is the valley phase (see Appendix~\ref{app:valleyphase_mos} for the definition, $\alpha_{v} = \phi_{v}(F)/2$ for $\phi_{v}$ in Eq.~\eqref{eq:valley_phase}). While the envelope spatial extent is of the order of $10$ nm, the valley oscillations vary on the scale $1/k_0\approx 0.10$ nm, which is comparable to the extent of the T center wavefunction.
\begin{figure*}[t!]
    \centering
    \includegraphics[width=\textwidth]{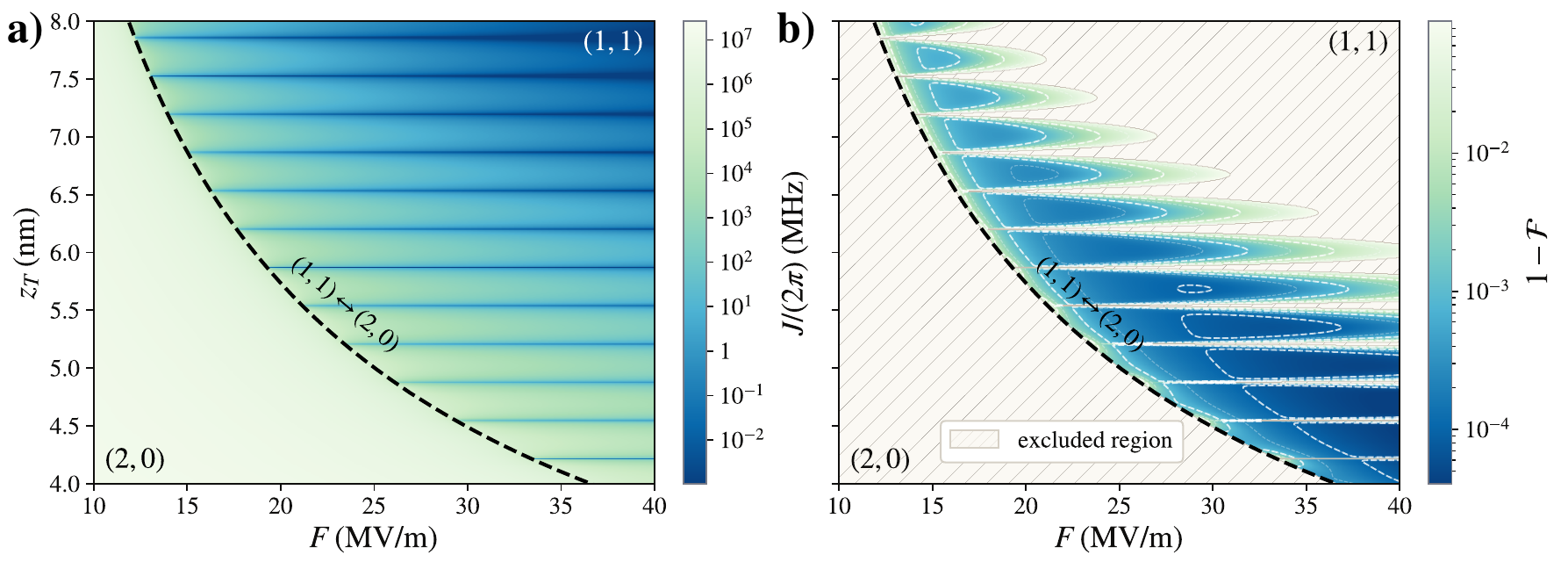}
    \caption{
    \textbf{GDQD-T exchange strength and SWAP gate infidelity as a function of T center depth and perpendicular electric field.}
\textbf{a)} 
Exchange strength $J/(2 \pi)$.  
The dashed black line  marks the bare  \((2,0)\leftrightarrow(1,1)\) charge transition,
\(\epsilon_T-\epsilon_D+U_T-U_{DT}=0\). The nearly horizontal minima in the
\((1,1)\) region arise from valley oscillation nodes in the tunnel coupling
\(t(F,z_T)\).
\textbf{b)} 
SWAP-gate infidelity $1-\mathcal{F}$, 
where \(\mathcal F\) is the average
SWAP-gate fidelity estimated for a rectangular exchange pulse in the
presence of quasi-static exchange noise from fluctuations of \(F\) and a
static Zeeman mismatch \(\Delta\omega/2\pi=5~\mathrm{MHz}\). The hatched
region marks points excluded by the numerical mask: only points on the \((1,1)\) side of the bare transition line
with \(J/2\pi \ge 10~\mathrm{MHz}\) are retained. Region labels indicate the
dominant charge sector on either side of the transition line. Both simulations assume perfect lateral alignment. 
}
\label{fig:exchange_infidelity_panel}
\end{figure*}

Since the model orbitals $\psi_T$ and $\psi_D$ are not exactly orthogonal, we construct an orthonormal localized basis by applying a standard  orthogonalization procedure (see Appendix~ \ref{app:hub}). The resulting states are Wannier-like orbitals centered on the defect and the QD. The fermionic creation and annihilation operators $p^\dagger_\sigma,p_\sigma$ and $d^\dagger_\sigma,d_\sigma$ entering the Hubbard Hamiltonian [Eq.~\eqref{eq:Hubbard}] are defined with respect to this orthonormal basis.
Using these wavefunctions together with the DFT-derived parameters $\epsilon_{T,b}$ and $U_T$, we evaluate the remaining Hubbard parameters numerically: the QD orbital energy $\epsilon_D(F)$, the QD onsite charging energy $U_D(F)$, the intersite Coulomb interaction $U_{DT}(F,z_T)$, and the tunnel coupling $t(F,z_T)$ (the evaluation procedure is described in Appendix~\ref{app:hub}). 
 Experimentally, the tunnel coupling \(t\) can in principle be extracted from the singlet anticrossing gap \(\Delta_{\rm gap}\) at the \((1,1)\leftrightarrow(2,0)\) charge transition, $|t|=\frac{\Delta_{\rm gap}}{2\sqrt{2}}.$
 
We obtain the exchange by diagonalizing the two-electron Hubbard Hamiltonian \eqref{eq:Hubbard} and taking the singlet-triplet splitting \(J=E_{T_0}-E_S\). In Fig.~\ref{fig:exchange_infidelity_panel} we plot $J/2\pi$ in MHz as a function of $F$ and $z_T$.
The black line marks the $(2,0)\leftrightarrow(1,1)$ charge transition. 
In the calculations, it is defined from the equality of the bare $(2,0)$ and $(1,1)$ configuration energies, i.e., neglecting tunnel hybridization by $t$,
$ \epsilon_T(F,z_T)-\epsilon_D(F)+U_T-U_{DT}(F,z_T)=0.$ As the interface electric field is increased, the T center level is raised relative to the GDQD level for the color center depths and the fields considered here, driving transfer of one electron from the T center to the GDQD. The large lowest singlet-triplet energy difference values in the $(2,0)$ charge configuration arise from the combination of the electrostatic energy difference and the Pauli principle. If one truncates the Hubbard Hamiltonian to the $(2,0)$ and $(1,1)$ charge configurations only, the singlet-triplet splitting in this approximation is $E_{T_0}-E_S=\bigl(\delta+\sqrt{\delta^2+8t^2}\bigr)/2$, with $\delta=\epsilon_D-\epsilon_T+U_{DT}-U_T$, which on the $(2,0)$ side ($\delta\gg|t|$) scales approximately linearly with the electric field (assuming a weak field dependence of $t, U_T, U_{DT}$ compared to the nearly linear dependence of the detuning $\epsilon_T-\epsilon_D$ on the electric field). In the $(1,1)$ charge configuration, the horizontal (approximately periodic in $z_T$) lines of small exchange are due to oscillations of the tunneling amplitude caused by valley interference in Eq.~\eqref{sqwf}. The T center wavefunction also has weight on the second carbon atom and on the hydrogen atom, which are neglected in the present single carbon-centered ansatz. These additional contributions sample different valley phases and can therefore partially fill in the exact nodes of the
tunneling matrix element.

Achieving $J/2\pi \sim 10~\mathrm{MHz}$ requires near-perfect spatial alignment: the QD electron must be positioned essentially on top of the defect laterally and brought into close proximity along the growth ($z$) direction (with the T center at depth $z_T$). Since the T center orbital is strongly localized, it samples the QD wavefunction only in a very small volume, and the GDQD-defect overlap remains small even in this favorable geometry. In our wavefunction model we find typical values $\langle \psi_D|\psi_T\rangle \sim 10^{-4}$ for $z_T\simeq 4$-$6$~nm. It is important to note that the overlap will strongly depend on the orientation of the T center. 

\subsection{SWAP gate fidelity estimation}
\label{sec:exchange_swap_fidelity}

To perform a SWAP gate between each T center and its proximal GDQD spin, the T centers are detuned from the cavity modes and the QD electron is shuttled to the T center site to maximize the exchange coupling.  We estimate the SWAP fidelity including quasi-static exchange noise (charge noise) and a static Zeeman gradient due to a \(g\)-factor mismatch between the T center and the GDQD spin.

We model the dynamics by
\begin{equation}
H_J(t)=J(t)\!\left(\mathbf S_1\!\cdot\!\mathbf S_2-\frac14\right)+\omega_1 S_1^z+\omega_2 S_2^z,
\label{eq:H_ex_def}
\end{equation}
with \(J(t)\) obtained from the \((1,1)\)-\((2,0)\) Hubbard model [Eq.~\eqref{eq:Hubbard}]. 
For the fidelity maps we approximate the effective interaction during shuttling by a rectangular exchange pulse with nominal amplitude \(J_0\) and duration \(t_g\), calibrated by \(J_0 t_g=\pi\).

(i) \emph{Exchange noise.}
We model quasi-static exchange fluctuations \(J_0\to J_0+\delta J\) with a Gaussian distribution
\begin{equation}
P(\delta J)=\frac{1}{\sqrt{2\pi}\sigma_J}\exp\!\left[-\frac{\delta J^2}{2\sigma_J^2}\right],
\qquad
\sigma_J=\Big|\frac{\partial J}{\partial F}\Big|\,\sigma_F,
\label{eq:deltaJ_def}
\end{equation}
where \(\partial J/\partial F\) is evaluated locally at each \((F,z_T)\).
We take \(\sigma_F=2.5\times10^{4}\,\mathrm{V/m}\) for the rms fluctuation of
the local vertical field. This value is obtained by integrating a \(1/f\)
electrochemical potential noise spectrum,
\(S_\mu(f)=A_\mu^2/f\), with
\(A_\mu^2\simeq100~\mu\mathrm{eV}^2/\mathrm{Hz}\) at \(1~\mathrm{Hz}\) \cite{spence2023probing},
over \(1~\mathrm{Hz}\)-\(10^{9}~\mathrm{Hz}\), giving
\(\sigma_\mu\simeq45~\mu\mathrm{eV}\). We then convert this energy noise to
field noise using the local field dependence of the QD electrochemical
potential, \(\sigma_F=\sigma_\mu/|\partial\mu_D/\partial F|\),
evaluated in the same field range. This value should be understood as an order of magnitude estimate, since the conversion from electrochemical potential noise (which varies for different devices) to local field noise depends on the device electrostatics and gate screening.

(ii) \emph{\(g\)-factor mismatch.}
We define the Zeeman mismatch as
\[
\Delta\omega \equiv \omega_1-\omega_2,
\qquad
\Delta\omega/2\pi=(\mu_B/h)B\,\Delta g .
\]
We take \(\Delta\omega/2\pi=5~\mathrm{MHz}\) in the simulations, corresponding to a \(g\)-factor difference of order \(10^{-2}\) at \(B\sim50~\mathrm{mT}\). The Overhauser field from the Si$^{29}$ and the hydrogen are neglected here. The ESR peak width is extracted from purified silicon~\cite{veldhorst2014addressable} \(2.4~\mathrm{kHz}\), about three orders of magnitude smaller than \(\Delta\omega/2\pi\).

We use the singlet-triplet basis
\(\{\ket{T_+},\ket{T_-},\ket{T_0},\ket{S}\}\), where
\(\ket{T_\pm}=\ket{\uparrow\uparrow},\ket{\downarrow\downarrow}\) and
\(\ket{T_0/S}=(\ket{\uparrow\downarrow}\pm\ket{\downarrow\uparrow})/\sqrt2\).
In this basis the ideal gate used in our simulation reads, up to a global phase,
\[
U_0\sim\mathrm{diag}\big(e^{-i\phi},e^{+i\phi},1,-1\big),
\qquad
\phi=t_g(\omega_1+\omega_2)/2 .
\]
The noisy gate is \(U\equiv U(J_0+\delta J,\Delta\omega)\). We then use the standard two-qubit average gate fidelity (\(d=4\)),
\begin{equation}
F_{\rm avg}(\delta J;\Delta\omega)=
\frac{\left|\mathrm{Tr}\!\left(U_0^\dagger U\right)\right|^2+4}{20}.
\label{eq:Favg_def}
\end{equation}
We then average \(F_{\rm avg}\) over the Gaussian distribution of \(\delta J\) in Eq.~\eqref{eq:deltaJ_def}, keeping \(\Delta\omega\) fixed. 

The resulting infidelity estimate is shown in the right panel of Fig.~\ref{fig:exchange_infidelity_panel}. For each point in the \((F,z_T)\) plane, we use the exchange value \(J(F,z_T)\) from the Hubbard model, calibrate a rectangular SWAP pulse by \(J_0t_g=\pi\), and evaluate the average fidelity after averaging over quasi-static exchange fluctuations. We only retain points on the \((1,1)\) side of the bare charge transition with \(J/2\pi\ge 10~\mathrm{MHz}\); the excluded region is hatched in the figure. Low-fidelity regions occur where the tunnel coupling is small, either at larger defect depths or near valley-induced nodes of the overlap, and near the charge transition, where \(J\) is especially sensitive to the electric field. For shallow implantation depths around \(z_T\simeq 5~\mathrm{nm}\), however, we find regions with SWAP infidelity of order \(10^{-4}\). This suggests that charge noise and Zeeman mismatch are unlikely to be the leading practical error sources in these regions.

We focus on the vertical electric field \(F\) fluctuations because this field component most strongly affects the Hubbard parameters in our model: it changes the vertical confinement of the GDQD state, the GDQD-defect detuning, the vertical overlap entering \(t\), and the Coulomb integrals. Lateral fluctuations are expected to be weaker at this level because they enter mainly through the smoother Gaussian envelope on the scale \(l_R\sim10~\mathrm{nm}\). Near the \((1,1)\leftrightarrow(2,0)\) transition, the resulting change in charge character makes the exchange especially sensitive to \(F\). Errors from lateral field noise, shuttling, charge relaxation, and nonadiabatic excitation of higher singlet branches are not included~\cite{turnerModellingImpactDevice2025}.

\section{Optical calibration of the SWAP operation}\label{sec5}

To calibrate the exchange pulse, we read out the T center spin optically after the interaction window. The T center spin is initialized optically in \(\ket{\uparrow}\) and the GDQD spin is prepared in \(\ket{\downarrow}\), so that the spin pair starts in \(\ket{\uparrow\downarrow}\), where the first arrow refers to the T center. The QD electron is then shuttled to the T center and back, which we approximate by a rectangular exchange pulse of height \(J_0\) and duration \(\tau\). The spin pair remains in the \((1,1)\) charge configuration during the whole sequence. After the pulse, the T center spin is measured using the spin-dependent cavity response of Sec.~\ref{sec2}.

With a Zeeman difference \(\Delta\omega\) between the T center and GDQD spins, the Hamiltonian in Eq.~\eqref{eq:H_ex_def} couples \(\ket{\uparrow\downarrow}\) and \(\ket{\downarrow\uparrow}\), and the probability to find the T center spin flipped is
\begin{equation}
P_{\downarrow}(\tau)=\frac{J_0^2}{\Omega^2}\sin^2\!\frac{\Omega\tau}{2},
\qquad
\Omega=\sqrt{\Delta\omega^2+J_0^2}.
\label{eq:Pflip}
\end{equation}
Here \(\Omega\) is the precession frequency set by \(J_0\) and \(\Delta\omega\). The populations of \(\ket{\uparrow\downarrow}\) and \(\ket{\downarrow\uparrow}\) do not change after the exchange is switched off, so \(P_\downarrow\) does not depend on the time between the pulse and the readout. If the GDQD spin is not initialized, the spin pair starts in \(\ket{\uparrow\uparrow}\) with a finite probability. This state is not affected by the exchange pulse, so the signal in Eq.~\eqref{eq:Pflip} is only reduced by the probability to start in \(\ket{\uparrow\downarrow}\). Thus, measuring \(P_\downarrow(\tau)\) provides a way to calibrate the local SWAP operation: the first maximum, at \(\Omega\tau=\pi\), gives the pulse duration, and its height \(J_0^2/\Omega^2\) gives the ratio \(J_0/\Delta\omega\).

\section{Discussion}
The estimates above suggest that a local T center-GDQD interface is physically plausible, but only in a rather constrained regime. The main requirement is sufficient defect-GDQD overlap. Because the T center orbital is strongly localized, MHz-scale exchange requires both a shallow implantation depth and close lateral alignment. In the present model, with a GDQD confinement length of order
\(10~\mathrm{nm}\), the exchange is already reduced to sub-MHz values for
\(z_T\sim 8~\mathrm{nm}\). 

Once MHz-scale exchange is available, the SWAP-fidelity estimates are encouraging: the quasistatic exchange noise and static Zeeman mismatch considered here do not by themselves preclude high-fidelity operation. The larger uncertainty is the microscopic estimate of \(J(F,z_T)\). DFT is used to fix the defect energetics and the orbital scale used here.
Uncertainties in the T center bulk charge transition energies with respect to those of the GDQD directly affect the ability to retain $(1,1)$ as the ground state. The relative charge transition energies may, however, be tuned to some degree with electric fields and strain. 
Also, the GDQD-defect tunnel coupling is still estimated from simplified model wavefunctions. More quantitative predictions will require atomistic input on the T center orbital tails, orientation dependence, and interface electrostatics.

The optical protocol considered here is only a proof of principle. With experimentally observed T center optical linewidths, the estimated cooperativity is too small for the simple polarization-based transmission scheme to be a possible near-term entanglement protocol. More practical implementations may use two-photon interference, single-photon heralding, or protocols tailored specifically to T centers.

Overall, the proposed interface can be viewed as a selected-pair transducer: if a shallow, well-aligned T center-GDQD pair can be found and calibrated, optical entanglement between T centers can be transferred into nearby gate-defined spin registers.

\section{Architectural outlook}
\label{sec:architectural}
Photons are unique as a non-local interaction mechanism in that they can be trapped in resonant cavities with lengths on the order of ten microns, and guided to travel in optical fibers up to kilometers without absorption on average. Thus, they offer connectivity at distances beyond nearest-neighbour exchange and shuttling. 
As such, access to such an optical interface could enable a range of architectural expansions for the GDQD spin qubit platform, from an increased connectivity on a monolithic device up to distributed quantum computing~\cite{monroe2014large,photonic2024distributed}. Higher connectivity allows for more efficient compilation of quantum algorithms~\cite{cowtan2019qubit}, and more efficient error correction codes~\cite{bravyi2010tradeoffs}. 
\par
Engineering a high-cooperativity spin-photon interface has been elusive in all materials platforms due to the lack of high-quality optical cavities, as well as device-integrable emitters. 
The diamond platform has recently addressed these challenges with the introduction of diamond membranes~\cite{ding2024high} and group-IV color centers~\cite{thiering2018ab}. 
Whereas fabrication of high-quality cavities is well established in silicon, the optical dephasing experienced by the T center is still an outstanding challenge, leading to reduced achievable cooperativities~\cite{zhang2025laser}. Furthermore, the three-atom structure potentially reduces the activation yield compared to single-atom defects. 
\par
It might be possible to reduce optical dephasing with materials and device engineering~\cite{islam2024cavity,zhang2025laser}. It is also possible to explore different quantum emitters. There are attempts in defect engineering, but the community still largely relies on serendipitously discovered  optically active spin defects, due to the limited predictive power of simulation tools. Some known alternatives include the other radiation damage centers (such as G-centers~\cite{saggio2024cavity}), some of which have non-zero spin states, and rare earth ions in silicon~\cite{gritsch2025optical}. Donors, such as selenium~\cite{morse2017photonic} or phosphorus~\cite{wu2021excited}, also have orbital transitions, but at lower energies (leading to larger photonic structure sizes) and hence at wavelengths with less support from existing photonic infrastructure.

\section*{Acknowledgments}
We thank R. Hanson, M. Pham Nguyen, E. Volkova, C. Primavera, A. Gali, C. Godfrin, and S. Bosco for helpful discussions. We thank Y. Zhu and G. Hautier for useful clarifications on DFT results, and for sharing the relevant DFT wavefunction data. This research was supported by the Horizon Europe programme of the European Union under grant agreement number 101174557 (QLSI2). C.E.-H. acknowledges support from the European Union through ERC DISQOVER (Grant No. 101219179) and the Dutch Research Council (NWO) through grant 601.QT.001. M.R.-R. acknowledges support from the Dutch Research Council (NWO) under Award Number Vidi TTW 22204. S.M.P. acknowledges funding from the Netherlands Organization for Scientific Research (NWO/OCW), as part of Quantum Limits (Project No. SUMMIT.1.1016). 

During the preparation of this manuscript, the authors used AI-based writing tools solely for spell-checking, language polishing, and sentence translation. The authors retained full responsibility for the scientific content, interpretations, and conclusions of this work.
\section*{Data availability}
Simulation software and data analysis scripts supporting this work are available at \doi{10.5281/zenodo.25332889}.
\appendix
\section{Derivation of the transmission coefficients}\label{app:transmission}

\subsection{States and notation}

We model the \textit{T}-center as a four-level system with two ground states and two optically excited states,
\begin{equation}
\ket{g_{\uparrow}},\qquad
\ket{g_{\downarrow}},\qquad
\ket{e_{\uparrow}},\qquad
\ket{e_{\downarrow}}.
\end{equation}
Here \(\ket{g_{\uparrow,\downarrow}}\) denote the two states of the ground-state manifold, while
\(\ket{e_{\uparrow,\downarrow}}\) denote the two states of the optically excited manifold, with bare Hamiltonian \(H_T\) given in the main text. Rather than the absolute level energies,
 the transmission problem is naturally expressed in terms of the optical transition frequencies
\begin{align}
\omega_{\uparrow\uparrow} &\equiv \omega_{e\uparrow}-\omega_{g\uparrow},
&
\omega_{\uparrow\downarrow} &\equiv \omega_{e\downarrow}-\omega_{g\uparrow},
\nonumber\\
\omega_{\downarrow\uparrow} &\equiv \omega_{e\uparrow}-\omega_{g\downarrow},
&
\omega_{\downarrow\downarrow} &\equiv \omega_{e\downarrow}-\omega_{g\downarrow}.
\label{eq:transition_freqs_appendix}
\end{align}
The first index labels the ground-state spin, and the second index labels the excited-state spin.

We denote the corresponding cavity-assisted optical couplings by
\begin{equation}
g_{\uparrow\uparrow},\qquad
g_{\uparrow\downarrow},\qquad
g_{\downarrow\uparrow},\qquad
g_{\downarrow\downarrow}.
\label{eq:optical_couplings_appendix}
\end{equation}
For example, \(g_{\uparrow\downarrow}\) couples \(\ket{g_\uparrow}\leftrightarrow \ket{e_\downarrow}\).

The optical coherence linewidths are denoted by
\begin{equation}
\gamma_{\uparrow\uparrow},\qquad
\gamma_{\uparrow\downarrow},\qquad
\gamma_{\downarrow\uparrow},\qquad
\gamma_{\downarrow\downarrow},
\label{eq:optical_linewidths_appendix}
\end{equation}
where each \(\gamma_{ss'}\) may include both population decay and pure dephasing of the corresponding optical coherence.

\subsection{Input-output relations}

We use the cavity, waveguide, and cavity-T center Hamiltonians of Sec.~\ref{sec2}A, Eqs.~\eqref{eq:Hcav}-\eqref{eq:Hcavwg}, with only the $H$-polarized mode coupled appreciably to the cavity and the orthogonal $V$-polarized mode effectively decoupled. The full Hamiltonian is
\begin{equation}
H=H_T+H_{\mathrm{cav}}+H_{\mathrm{wg}}+H_{\mathrm{cav\text{-}wg}}+H_{\mathrm{int}}.
\end{equation}

We now derive the input-output relations for the waveguide fields. The Heisenberg equation for \(b_\mu(x,t)\) gives
\begin{equation}
\partial_t b_\mu(x,t)
=
-i[b_\mu(x,t),H].
\label{eq:heisenberg_b_start_appendix}
\end{equation}
Using Eqs.~\eqref{eq:Hwg} and \eqref{eq:Hcavwg}, one finds
\begin{equation}
\left(\partial_t+v_\mu\partial_x\right)b_\mu(x,t)
=
-i\lambda^{*}_\mu\,\delta(x)\,a(t).
\label{eq:transport_eq_appendix}
\end{equation}

Integrating Eq.~\eqref{eq:transport_eq_appendix} across an infinitesimal interval around \(x=0\) yields the discontinuity condition
\begin{equation}
v_\mu\Big[b_\mu(0^+,t)-b_\mu(0^-,t)\Big]
=
-i\lambda_\mu^{*} a(t).
\label{eq:jump_condition_appendix}
\end{equation}
Defining the incoming and outgoing fields as
\begin{equation}
c_{\mu,\mathrm{in}}(t)\equiv \sqrt{v_{\mu}} b_\mu(0^-,t),
\qquad
c_{\mu,\mathrm{out}}(t)\equiv \sqrt{v_{\mu}} b_\mu(0^+,t),
\label{eq:binbout_def_appendix}
\end{equation}
we  obtain:
\begin{equation}
c_{\mu,\mathrm{out}}(t)
=
c_{\mu,\mathrm{in}}(t)
-
i\frac{\lambda_\mu^{*}}{\sqrt{v_\mu}}a(t).
\label{eq:binbout_raw_appendix}
\end{equation}

Introducing the external cavity decay rate into polarization channel \(\mu\),
\begin{equation}
\kappa_\mu\equiv \frac{|\lambda_\mu|^2}{v_\mu},
\label{eq:kappa_mu_appendix}
\end{equation}
and fixing the phase convention as \(\lambda_\mu=i\sqrt{\kappa_\mu v_\mu}\), Eq.~\eqref{eq:binbout_raw_appendix} takes the standard form

\begin{equation}
c_{\mu,\mathrm{out}}(t)
=
c_{\mu,\mathrm{in}}(t)-\sqrt{\kappa_\mu}\,a(t),
\label{eq:binbout_standard_appendix}
\end{equation}
where $c-$operators satisfy 
\begin{equation}
    \begin{gathered}
{\left[c_{\mu, \text {in }}(t), c_{\nu, \text {in }}^{\dagger}\left(t^{\prime}\right)\right]=\delta_{\mu  \nu}\delta\left(t-t^{\prime}\right),} \\
{\left[c_{\mu, \text {out }}(t), c_{\nu, \text {out }}^{\dagger}\left(t^{\prime}\right)\right]=\delta_{\mu  \nu}\delta\left(t-t^{\prime}\right) .}
\end{gathered}
\end{equation}
Since the \(V\)-polarized mode is taken to be decoupled from the cavity, one has
\begin{equation}
c_{V,\mathrm{out}}(t)=c_{V,\mathrm{in}}(t).
\label{eq:V_channel_appendix}
\end{equation}

To account for unmonitored photon loss (modelling imperfect coupling between the fiber and the cavity), we further introduce a parasitic cavity decay rate \(\kappa_{\mathrm{loss}}\).

\subsection{Transmission coefficients in the linear-response regime}

We now derive the spin-dependent transmission coefficients for an \(H\)-polarized input field in the weak-drive regime. Since the \(V\)-polarized mode is decoupled from the cavity, it is transmitted trivially,
\begin{equation}
t_V(\omega)=1.
\end{equation}
We therefore focus on the \(H\)-polarized channel.

For a monochromatic input at frequency \(\omega\), we use the steady-state ansatz
\begin{align}
\langle c_{H,\mathrm{in}}(t)\rangle &= \beta_{\mathrm{in}} e^{-i\omega t},
&
\langle c_{H,\mathrm{out}}(t)\rangle &= \beta_{\mathrm{out}} e^{-i\omega t},
\\
\langle a(t)\rangle &= \alpha e^{-i\omega t},
&
\langle \ket{g_s}\!\bra{e_{s'}}(t)\rangle &= s_{ss'} e^{-i\omega t},
\end{align}
where \(s,s'\in\{\uparrow,\downarrow\}\). The \(H\)-polarized transmission amplitude is then
\begin{equation}
t_H(\omega)\equiv \frac{\beta_{\mathrm{out}}}{\beta_{\mathrm{in}}}.
\end{equation}
Using the input-output relation,
\begin{equation}
c_{H,\mathrm{out}}(t)=c_{H,\mathrm{in}}(t)-\sqrt{\kappa_H}\,a(t),
\end{equation}
we obtain
\begin{equation}
t_H(\omega)=1-\sqrt{\kappa_H}\,\frac{\alpha}{\beta_{\mathrm{in}}}.
\label{eq:t_from_alpha}
\end{equation}
When the T center is initialized in a definite ground-state spin
\(\ket{g_s}\), this relation gives the spin-conditioned transmission
coefficient \(t_H^{(s)}(\omega)\), with the corresponding steady-state
cavity amplitude \(\alpha_s\).

We use the symmetric regularization at the coupling point,
\begin{equation}
c_H(0,t)\equiv \frac{c_{H,\mathrm{in}}(t)+c_{H,\mathrm{out}}(t)}{2}.
\end{equation}

Substituting this into the cavity equation, taking the expectation value, and using the monochromatic ansatz gives
\begin{align}
-i\omega \alpha ={}&
-\left(i\omega_c+\kappa_{\mathrm{loss}}+\frac{\kappa_H}{2}\right)\alpha
-\frac{i}{2}\Big(
g_{\uparrow\uparrow}^* s_{\uparrow\uparrow}
+
g_{\uparrow\downarrow}^* s_{\uparrow\downarrow}
\notag\\
&\hspace{2.0cm}
+
g_{\downarrow\uparrow}^* s_{\downarrow\uparrow}
+
g_{\downarrow\downarrow}^* s_{\downarrow\downarrow}
\Big)
+\sqrt{\kappa_H}\,\beta_{\mathrm{in}} .
\end{align}
Equivalently,
\begin{align}
0={}&
\left[i\Delta_c-\kappa\right]\alpha
-\frac{i}{2}\Big(
g_{\uparrow\uparrow}^* s_{\uparrow\uparrow}
+
g_{\uparrow\downarrow}^* s_{\uparrow\downarrow}
\notag\\
&\hspace{2.0cm}
+
g_{\downarrow\uparrow}^* s_{\downarrow\uparrow}
+
g_{\downarrow\downarrow}^* s_{\downarrow\downarrow}
\Big)
+\sqrt{\kappa_H}\,\beta_{\mathrm{in}} ,
\label{eq:cavity_eq_appendix}
\end{align}

where $\Delta_c \equiv \omega-\omega_c $, $\kappa\equiv \kappa_{\mathrm{loss}}+\kappa_{H}/2$.
\subsection{Initial state \(\ket{g_\uparrow}\)}
Assume first that the \textit{T}-center is initially prepared in \(\ket{g_\uparrow}\). We consider the regime
\begin{equation}
\omega_c \approx \omega \approx \omega_{\uparrow\uparrow},
\end{equation}
while the remaining optical transitions are far detuned on the scale of their cavity couplings. In the weak-drive limit, the dynamics is restricted to the zero- and one-excitation sectors. The near-resonant part of this manifold is spanned by
\(\ket{1,g_\uparrow}\) and \(\ket{0,e_\uparrow}\), which must therefore be retained exactly. By contrast, the state \(\ket{0,e_\downarrow}\) is accessed only off-resonantly and contributes virtually, while states involving \(\ket{g_\downarrow}\) do not enter at leading order for the chosen initial condition.

Introducing the detunings
\begin{equation}
\Delta_{\uparrow\uparrow}=\omega-\omega_{\uparrow\uparrow},
\qquad
\Delta_{\uparrow\downarrow}=\omega-\omega_{\uparrow\downarrow},
\end{equation}
the relevant operator equations of motion are
\begin{align}
0={}&
\left(i\Delta_{\uparrow\uparrow}-\gamma_{\uparrow\uparrow}\right)\ket{g_\uparrow}\!\bra{e_\uparrow}
-\frac{i}{2}g_{\uparrow\uparrow}a
\left(
\ket{g_\uparrow}\!\bra{g_\uparrow}
-
\ket{e_\uparrow}\!\bra{e_\uparrow}
\right)
\notag\\
&\hspace{1.0cm}
+\frac{i}{2}g_{\uparrow\downarrow}a\,\ket{e_\downarrow}\!\bra{e_\uparrow}
-\frac{i}{2}g_{\downarrow\uparrow}a\,\ket{g_\uparrow}\!\bra{g_\downarrow},
\label{eq:suu_op_det2}
\\
0={}&
\left(i\Delta_{\uparrow\downarrow}-\gamma_{\uparrow\downarrow}\right)\ket{g_\uparrow}\!\bra{e_\downarrow}
-\frac{i}{2}g_{\uparrow\downarrow}a
\left(
\ket{g_\uparrow}\!\bra{g_\uparrow}
-
\ket{e_\downarrow}\!\bra{e_\downarrow}
\right)
\notag\\
&\hspace{1.0cm}
+\frac{i}{2}g_{\uparrow\uparrow}a\,\ket{e_\uparrow}\!\bra{e_\downarrow}
-\frac{i}{2}g_{\downarrow\downarrow}a\,\ket{g_\uparrow}\!\bra{g_\downarrow}.
\label{eq:sud_op_det2}
\end{align}

We denote the relevant expectation values as
\begin{equation}
\begin{aligned}
P_{g_\uparrow}&\equiv \langle \ket{g_\uparrow}\!\bra{g_\uparrow}\rangle,\qquad
P_{e_\uparrow}\equiv \langle \ket{e_\uparrow}\!\bra{e_\uparrow}\rangle,\qquad
P_{e_\downarrow}\equiv \langle \ket{e_\downarrow}\!\bra{e_\downarrow}\rangle,\\
c_g&\equiv \langle \ket{g_\uparrow}\!\bra{g_\downarrow}\rangle,\qquad
c_e\equiv \langle \ket{e_\downarrow}\!\bra{e_\uparrow}\rangle.
\end{aligned}
\end{equation}

In the weak-drive regime, expanded around the initial state \(\ket{g_\uparrow}\), these quantities scale as
\begin{align}
\alpha,\ s_{\uparrow\uparrow},\ s_{\uparrow\downarrow} &= O(\beta_{\mathrm{in}}),\\
P_{e_\uparrow},\ P_{e_\downarrow},\ 1-P_{g_\uparrow},\ c_g,\ c_e
&= O(|\beta_{\mathrm{in}}|^2).
\end{align}

Using the order estimates above,
\begin{align}
\alpha P_{g_\uparrow}
&=
\alpha\left[1+O(|\beta_{\mathrm{in}}|^2)\right]
=
\alpha+O(|\beta_{\mathrm{in}}|^3),
\\
\alpha P_{e_\uparrow} &= O(|\beta_{\mathrm{in}}|^3),
\qquad
\alpha P_{e_\downarrow} = O(|\beta_{\mathrm{in}}|^3),
\\
\alpha c_g &= O(|\beta_{\mathrm{in}}|^3),
\qquad
\alpha c_e = O(|\beta_{\mathrm{in}}|^3).
\end{align}
Therefore, to linear order in the drive amplitude,
\begin{align}
0&=
\left(i\Delta_{\uparrow\uparrow}-\gamma_{\uparrow\uparrow}\right)s_{\uparrow\uparrow}
-\frac{i}{2}g_{\uparrow\uparrow}\alpha
+O(|\beta_{\mathrm{in}}|^3),
\\
0&=
\left(i\Delta_{\uparrow\downarrow}-\gamma_{\uparrow\downarrow}\right)s_{\uparrow\downarrow}
-\frac{i}{2}g_{\uparrow\downarrow}\alpha
+O(|\beta_{\mathrm{in}}|^3).
\end{align}

Taking expectation values and using
\begin{align}
s_{\downarrow\uparrow} &= O(|\beta_{\mathrm{in}}|^2),
&
s_{\downarrow\downarrow} &= O(|\beta_{\mathrm{in}}|^2),
\end{align}
the cavity equation becomes to linear order in the drive amplitude,
\begin{equation}
0=(i\Delta_c-\kappa)\alpha-\frac{i}{2}\left(g_{\uparrow\uparrow}^* s_{\uparrow\uparrow}+g_{\uparrow\downarrow}^* s_{\uparrow\downarrow}\right)+\sqrt{\kappa_H}\,\beta_{\mathrm{in}}+O(|\beta_{\mathrm{in}}|^2).
\label{eq:cavity_eq_lin_up}
\end{equation}

Dropping terms beyond linear order, the equations for the amplitudes
\(\alpha\), \(s_{\uparrow\uparrow}\), and \(s_{\uparrow\downarrow}\) can be written in matrix form as
\begin{equation}
M_{\uparrow}(\omega)
\begin{pmatrix}
\alpha\\
s_{\uparrow\uparrow}\\
s_{\uparrow\downarrow}
\end{pmatrix}
=
\begin{pmatrix}
-\sqrt{\kappa_H}\,\beta_{\mathrm{in}}\\
0\\
0
\end{pmatrix},
\label{eq:matrix_eq_up}
\end{equation}
where
\begin{equation}
M_{\uparrow}(\omega)=
\begin{pmatrix}
i\Delta_c-\kappa & -\dfrac{i}{2}g_{\uparrow\uparrow}^* & -\dfrac{i}{2}g_{\uparrow\downarrow}^*\\[2mm]
-\dfrac{i}{2}g_{\uparrow\uparrow} & i\Delta_{\uparrow\uparrow}-\gamma_{\uparrow\uparrow} & 0\\[2mm]
-\dfrac{i}{2}g_{\uparrow\downarrow} & 0 & i\Delta_{\uparrow\downarrow}-\gamma_{\uparrow\downarrow}
\end{pmatrix}.
\label{eq:M_up}
\end{equation}

Using Eq.~\eqref{eq:t_from_alpha}, the transmission coefficient for the initial spin-up state becomes
\begin{equation}
t_H^{(\uparrow)}(\omega)
=
1+\kappa_H\left[M_{\uparrow}^{-1}(\omega)\right]_{11}.
\label{eq:tH_matrix_up}
\end{equation}
In the matrix \eqref{eq:M_up} the two optical coherences couple to the cavity amplitude but not to each other, so they can be eliminated exactly. The second and third rows of Eq.~\eqref{eq:matrix_eq_up} give
\begin{equation}
s_{\uparrow\uparrow}=\frac{i\,g_{\uparrow\uparrow}\,\alpha}{2\bigl(i\Delta_{\uparrow\uparrow}-\gamma_{\uparrow\uparrow}\bigr)},
\qquad
s_{\uparrow\downarrow}=\frac{i\,g_{\uparrow\downarrow}\,\alpha}{2\bigl(i\Delta_{\uparrow\downarrow}-\gamma_{\uparrow\downarrow}\bigr)},
\end{equation}
and substituting these into the first row yields a closed equation for the cavity amplitude,
\begin{equation}
\left[
i\Delta_c-\kappa
+\frac{|g_{\uparrow\uparrow}|^2}{4\bigl(i\Delta_{\uparrow\uparrow}-\gamma_{\uparrow\uparrow}\bigr)}
+\Sigma_\uparrow(\omega)
\right]\alpha
=-\sqrt{\kappa_H}\,\beta_{\mathrm{in}},
\end{equation}
\begin{equation}
\Sigma_\uparrow(\omega)=\frac{|g_{\uparrow\downarrow}|^2}{4\bigl(i\Delta_{\uparrow\downarrow}-\gamma_{\uparrow\downarrow}\bigr)}.
\end{equation}
Using Eq.~\eqref{eq:tH_matrix_up}, the transmission coefficient is then
\begin{equation}
t_H^{(\uparrow)}(\omega)=
1-\frac{\kappa_H(-i\Delta_{\uparrow\uparrow}+\gamma_{\uparrow\uparrow})}
{\bigl(i\Delta_c-\kappa+\Sigma_\uparrow(\omega)\bigr)\bigl(i\Delta_{\uparrow\uparrow}-\gamma_{\uparrow\uparrow}\bigr)+|g_{\uparrow\uparrow}|^2/4}.
\end{equation}
\subsection{Initial state \(\ket{g_\downarrow}\)}
Now assume the T center is prepared in \(\ket{g_{\downarrow}}\). All optical transitions from this state are far detuned from the cavity and drive frequency on the scale of the corresponding couplings \(g_{\downarrow\uparrow}\) and \(g_{\downarrow\downarrow}\). Since for this initial state
\begin{equation}
s_{\uparrow\uparrow},\ s_{\uparrow\downarrow}=O(|\beta_{\mathrm{in}}|^3),
\end{equation}
the cavity equation in the weak-drive approximation becomes
\begin{equation}
0=(i\Delta_c-\kappa)\alpha-\frac{i}{2}\left(g_{\downarrow\uparrow}^* s_{\downarrow\uparrow}+g_{\downarrow\downarrow}^* s_{\downarrow\downarrow}\right)+\sqrt{\kappa_H}\,\beta_{\mathrm{in}}+O(|\beta_{\mathrm{in}}|^3).
\end{equation}
The relevant equations of motion are
\begin{align}
0={}&
\left(i\Delta_{\downarrow\downarrow}-\gamma_{\downarrow\downarrow}\right)\ket{g_\downarrow}\!\bra{e_\downarrow}
-\frac{i}{2}g_{\downarrow\downarrow}a
\left(
\ket{g_\downarrow}\!\bra{g_\downarrow}
-
\ket{e_\downarrow}\!\bra{e_\downarrow}
\right)
\notag\\
&\hspace{1.0cm}
+\frac{i}{2}g_{\downarrow\uparrow}a\,\ket{e_\uparrow}\!\bra{e_\downarrow}
-\frac{i}{2}g_{\uparrow\downarrow}a\,\ket{g_\downarrow}\!\bra{g_\uparrow},
\\
0={}&
\left(i\Delta_{\downarrow\uparrow}-\gamma_{\downarrow\uparrow}\right)\ket{g_\downarrow}\!\bra{e_\uparrow}
-\frac{i}{2}g_{\downarrow\uparrow}a
\left(
\ket{g_\downarrow}\!\bra{g_\downarrow}
-
\ket{e_\uparrow}\!\bra{e_\uparrow}
\right)
\notag\\
&\hspace{1.0cm}
+\frac{i}{2}g_{\downarrow\downarrow}a\,\ket{e_\downarrow}\!\bra{e_\uparrow}
-\frac{i}{2}g_{\uparrow\uparrow}a\,\ket{g_\downarrow}\!\bra{g_\uparrow}.
\end{align}
Taking expectation values and using

\begin{equation}
\begin{aligned}
P_{g_\downarrow}
&\equiv
\Big\langle \ket{g_\downarrow}\!\bra{g_\downarrow}\Big\rangle
=
1+O(|\beta_{\mathrm{in}}|^2),
\\
P_{e_\uparrow}
&\equiv
\Big\langle \ket{e_\uparrow}\!\bra{e_\uparrow}\Big\rangle
=
O(|\beta_{\mathrm{in}}|^2),
\\
P_{e_\downarrow}
&\equiv
\Big\langle \ket{e_\downarrow}\!\bra{e_\downarrow}\Big\rangle
=
O(|\beta_{\mathrm{in}}|^2),
\\
c_g
&\equiv
\Big\langle \ket{g_\downarrow}\!\bra{g_\uparrow}\Big\rangle
=
O(|\beta_{\mathrm{in}}|^2),
\\
c_e
&\equiv
\Big\langle \ket{e_\uparrow}\!\bra{e_\downarrow}\Big\rangle
=
O(|\beta_{\mathrm{in}}|^2)
\end{aligned}
\end{equation}
the cubic terms can be neglected, and to linear order one obtains
\begin{align}
0={}&
\left(i\Delta_{\downarrow\downarrow}-\gamma_{\downarrow\downarrow}\right)s_{\downarrow\downarrow}
-\frac{i}{2}g_{\downarrow\downarrow}\alpha
+O(|\beta_{\mathrm{in}}|^3),
\\
0={}&
\left(i\Delta_{\downarrow\uparrow}-\gamma_{\downarrow\uparrow}\right)s_{\downarrow\uparrow}
-\frac{i}{2}g_{\downarrow\uparrow}\alpha
+O(|\beta_{\mathrm{in}}|^3).
\end{align}
Dropping terms beyond linear order, the equations for the amplitudes
\(\alpha\), \(s_{\downarrow\downarrow}\), and \(s_{\downarrow\uparrow}\) can be written in matrix form as
\begin{equation}
M_{\downarrow}(\omega)
\begin{pmatrix}
\alpha\\
s_{\downarrow\downarrow}\\
s_{\downarrow\uparrow}
\end{pmatrix}
=
\begin{pmatrix}
-\sqrt{\kappa_H}\,\beta_{\mathrm{in}}\\
0\\
0
\end{pmatrix},
\label{eq:matrix_eq_down}
\end{equation}
where
\begin{equation}
M_{\downarrow}(\omega)=
\begin{pmatrix}
i\Delta_c-\kappa & -\dfrac{i}{2}g_{\downarrow\downarrow}^* & -\dfrac{i}{2}g_{\downarrow\uparrow}^*\\[2mm]
-\dfrac{i}{2}g_{\downarrow\downarrow} & i\Delta_{\downarrow\downarrow}-\gamma_{\downarrow\downarrow} & 0\\[2mm]
-\dfrac{i}{2}g_{\downarrow\uparrow} & 0 & i\Delta_{\downarrow\uparrow}-\gamma_{\downarrow\uparrow}
\end{pmatrix}.
\label{eq:M_down}
\end{equation}
Eliminating the two coherences exactly, as in the previous subsection, gives
\begin{equation}
\left[M_{\downarrow}^{-1}(\omega)\right]_{11}
=
\frac{1}{i\Delta_c-\kappa+\Sigma_{\downarrow}(\omega)},
\end{equation}
where now both transitions out of \(\ket{g_\downarrow}\) are off resonant and enter the self-energy,
\begin{equation}
\Sigma_{\downarrow}=
\frac{|g_{\downarrow\downarrow}|^2}{4(i\Delta_{\downarrow\downarrow}-\gamma_{\downarrow\downarrow})}
+
\frac{|g_{\downarrow\uparrow}|^2}{4(i\Delta_{\downarrow\uparrow}-\gamma_{\downarrow\uparrow})}.
\end{equation}

The resulting transmission coefficient is therefore
\begin{equation}
t_{H}^{(\downarrow)}(\omega)=
\frac{i\Delta_c+\Sigma_{\downarrow}-\kappa_{\mathrm{loss}}+\dfrac{\kappa_H}{2}}
{i\Delta_c+\Sigma_{\downarrow}-\kappa_{\mathrm{loss}}-\dfrac{\kappa_H}{2}}.
\end{equation}

\section{Details of the heralding protocol}
\label{app:two_tcenter_protocol}

In this Appendix we give the algebraic details of the minimal two-T center heralding protocol discussed in Sec.~\ref{sec3}.

Each T center is initialized in
\begin{align}
\ket{i}=\frac{\ket{\uparrow}+\ket{\downarrow}}{\sqrt{2}},
\end{align}
and the photon is prepared in
\begin{align}
\frac{\ket{H}+\ket{V}}{\sqrt{2}}.
\end{align}
The photon interacts first with T center 1, then passes through a half-wave plate (HWP) at angle \(\theta=\pi/4\), and finally interacts with T center 2. In the \(\{\ket{H},\ket{V}\}\) basis, the HWP acts as
\begin{align}
U_{\mathrm{HWP}}(\theta)=
\begin{pmatrix}
\cos(2\theta) & \sin(2\theta) \\
\sin(2\theta) & -\cos(2\theta)
\end{pmatrix},
\end{align}
so that at \(\theta=\pi/4\) it exchanges \(\ket{H}\leftrightarrow\ket{V}\).

Assuming identical cavity-T center systems, the state before the final photon measurement is
\begin{align}
\ket{f}
=
U_{\mathrm{ph},2}\,
U_{\mathrm{HWP}}(\pi/4)\,
U_{\mathrm{ph},1}
\ket{i}_1\otimes \ket{i}_2\otimes \frac{\ket{H}+\ket{V}}{\sqrt{2}},
\end{align}
which evaluates to
\begin{align}
\ket{f}
=
\frac{1}{2\sqrt{2}}
\Big[
    &\left(t_{\uparrow}\ket{\uparrow}_1+t_{\downarrow}\ket{\downarrow}_1\right)
    \left(\ket{\uparrow}_2+\ket{\downarrow}_2\right)\ket{V}
    \nonumber\\
    +\;&
    \left(t_{\uparrow}\ket{\uparrow}_2+t_{\downarrow}\ket{\downarrow}_2\right)
    \left(\ket{\uparrow}_1+\ket{\downarrow}_1\right)\ket{H}
\Big].
\label{eq:twoT_final_state_before_measurement_app}
\end{align}

We measure the photon in the diagonal linear-polarization basis
\begin{align}
\ket{D}=\frac{\ket{H}+\ket{V}}{\sqrt{2}},
\qquad
\ket{A}=\frac{\ket{H}-\ket{V}}{\sqrt{2}}.
\end{align}

For the antisymmetric outcome \(\ket{A}\), the two-spin state is projected onto
\begin{align}
\ket{\Psi^-}
=
\frac{1}{\sqrt{2}}
\left(
\ket{\uparrow}_1\ket{\downarrow}_2
-
\ket{\downarrow}_1\ket{\uparrow}_2
\right)
\end{align}
with unit fidelity,
\begin{align}
F_{\Psi^-}=1,
\end{align}
and success probability
\begin{align}
P_A=\frac{|t_{\downarrow}-t_{\uparrow}|^2}{8}.
\label{eq:success_PA_app}
\end{align}

For the complementary outcome \(\ket{D}\), the postselected spin state has support on the three Bell states
\begin{align}
\ket{\Psi^+}
&=
\frac{1}{\sqrt{2}}
\left(
\ket{\uparrow}_1\ket{\downarrow}_2
+
\ket{\downarrow}_1\ket{\uparrow}_2
\right),\\[4pt]
\ket{\Phi^\pm}
&=
\frac{1}{\sqrt{2}}
\left(
\ket{\uparrow}_1\ket{\uparrow}_2
\pm
\ket{\downarrow}_1\ket{\downarrow}_2
\right).
\end{align}
The corresponding fidelities are
\begin{align}
F_{\Psi^+}^2
&=
\frac{|t_{\downarrow}+t_{\uparrow}|^2}
{2|t_{\downarrow}|^2+2|t_{\uparrow}|^2+|t_{\uparrow}+t_{\downarrow}|^2},
\\[4pt]
F_{\Phi^\pm}^2
&=
\frac{|t_{\downarrow}\pm t_{\uparrow}|^2}
{2|t_{\downarrow}|^2+2|t_{\uparrow}|^2+|t_{\uparrow}+t_{\downarrow}|^2},
\end{align}
and the total probability for outcome \(\ket{D}\) is
\begin{align}
P_D
=
\frac{
2|t_{\downarrow}|^2
+
2|t_{\uparrow}|^2
+
|t_{\uparrow}+t_{\downarrow}|^2
}{8}.
\end{align}

\section{Estimated cavity quality factor and resulting cooperativity}
\label{sec:quality_factor_estimation}

High-cooperativity optical interfaces require cavities with sufficiently large quality factor \(Q\). In the present geometry, the metal gates used to define the proximal quantum dots introduce absorption of the cavity field. The corresponding absorptive quality factor can be estimated as~\cite{xu2009influence}
\begin{align}
Q_{\mathrm{abs}} = \frac{1}{2\Gamma_{\mathrm{metal}}}\frac{n_r}{n_i},
\end{align}
where \(n_r\) and \(n_i\) are the real and imaginary parts of the complex refractive index of the lossy material, and the confinement factor
\begin{align}
\Gamma_{\mathrm{metal}} =
\frac{\int_{\mathrm{metal}} d^3\mathbf r\, \frac{1}{2}\varepsilon(\mathbf r)\,|\mathbf E(\mathbf r)|^2}
{\int_{\mathrm{all\ space}} d^3\mathbf r\, \frac{1}{2}\varepsilon(\mathbf r)\,|\mathbf E(\mathbf r)|^2}
\end{align}
is the fraction of electromagnetic energy stored in the lossy material. Here \(\varepsilon(\mathbf r)\) is the real-valued permittivity and \(\mathbf E(\mathbf r)\) is the cavity electric field profile.

For highly doped (\(10^{20}\,\mathrm{cm}^{-3}\)) polysilicon at \(\lambda=1.3~\upmu\mathrm{m}\), we take \(n_r=3.24\) and \(n_i=0.0211\)~\cite{lubberts1981optical,laghla1997optical}. Since the corresponding penetration depth,
$\delta=\lambda/(4\pi n_i)\approx 5~\upmu\mathrm{m}$,
is much larger than the gate thickness, the optical field samples essentially the full gate volume rather than only a thin surface layer.

We compute $\Gamma_{\mathrm{metal}}$ from a finite-difference time-domain simulation of a resonant 1D photonic-crystal cavity using Tidy3D~\cite{tidy3d1DPhCExample}. The simulated cavity has width \(w_y=380\) nm, thickness \(w_z=300\) nm, hole dimensions \(h_x=140\) nm and \(h_y=230\) nm, lattice constant \(a=280\) nm, taper constant \(t=0.97\), and \(16\) tapered holes. Using the simulated cavity mode and the material permittivities, we estimate $\Gamma_{\mathrm{metal}}$ for different gate layouts.

For an array of \(7\) polysilicon gates along \(y\), each with width and height \(30\) nm, oxide thickness \(h_{\mathrm{ox}}=5\) nm, and planar vias extending from the cavity region to the edge of the simulation cell, we obtain
$\Gamma_{\mathrm{metal}} = 2.55\times10^{-3}$,
which gives
$Q_{\mathrm{abs}} \approx 3.01\times10^{4}$.
For a geometry with vertical vias and oxide thickness \(h_{\mathrm{ox}}=20\) nm, we obtain
$\Gamma_{\mathrm{metal}} = 0.658 \times 10^{-3}$,
corresponding to
$Q_{\mathrm{abs}} \approx 1.167\times10^{5}$.

These values are comparable to or larger than the quality factors currently achieved in silicon photonic-crystal cavities with implanted color centers, which are typically limited to \(\mathcal O(10^{4})\) by implantation-induced losses~\cite{komza2025multiplexed}. This suggests that metal gate absorption need not be the dominant limitation in present-day devices.
\par
The expected quality factor can be translated to an estimate of cooperativity  
\begin{align}
\mathcal{C} := \dfrac{4 (g/2)^2}{ (2\kappa)(2 \gamma_{2}) },
\label{eq:cooperativity_definition}
\end{align} 
where the inverse coherence time $\gamma_{2} = \gamma_{1}/2 + \gamma_{\phi}$. The atom-photon coupling rate $g$ coincides with the relevant $g_{\uparrow \uparrow}$ of Eq.~\eqref{eq:H_cavity_T_center}. 
For zero dephasing, $\mathcal{C} \to 4 (g/2)^2 / ( (2 \kappa) \gamma_{1} )$. 
Furthermore,  $\gamma_{1} := 1/T_{1}$ is the total inverse lifetime, $\gamma_{\phi}$ the pure dephasing rate.  
We define the Purcell factor $\mathcal{F}_{P} =  (\gamma_{1\,\mathrm{tot\,ZPL}})/\gamma_{1\,\mathrm{ZPL}} = (\gamma_{1 c} + \gamma_{1\,\mathrm{ZPL}}) / \gamma_{1\,\mathrm{ZPL}}$, where $\gamma_{1 c}$ is the rate of emission into the cavity and 
\begin{align}
\gamma_{1\,\mathrm{ZPL}} := \mathrm{DW} \, \mathrm{QE} \, \gamma_{1}. 
\label{eq:ZPL_lifetime_definition}
\end{align}
Here, $\mathrm{QE}$ is the radiative quantum efficiency and $\mathrm{DW}$ the Debye-Waller factor. 
In the absence of dephasing, $\mathcal{F}_{P}-1 = 4 (g/2)^2 / [ (2 \kappa) \gamma_{1\,\mathrm{ZPL}} ] =: \mathcal{C}_{\mathrm{max}}$, 
$\kappa = \kappa_{\mathrm{loss}} + \kappa_{H}/2$ is the cavity decay rate of Sec.~\ref{sec:spin_dependent_transmission_coefficients}. In the presence of dephasing, $\mathcal{F}_{P}-1 > \mathcal{C}$.
\par
To estimate the cooperativity, we use a $g$ estimated from the experiment of Ref.~\cite{islam2024cavity}, as well as an optimistic ballpark estimate. 
From the reported $2\kappa/(2 \pi) = 34.3$ GHz and decrease in total lifetime of $\mathcal{F}_{\mathrm{P}\,\mathrm{msmt}} = 5.0$ we get the maximal $\mathcal{C}_{\mathrm{max}}+1 = \mathcal{F}_{\mathrm{P}} = (\mathcal{F}_{\mathrm{P}\,\mathrm{msmt}}-1)/(\mathrm{DW}\,\mathrm{QE}) + 1 = 97.1$. 
The T center has $\mathrm{DW} = 0.23$, and the protium isotope $\mathrm{QE} = 18.1\%$~\cite{kazemi2026giant,protiumfootnote}. 
\par
The T center with the deuterium-isotope of hydrogen has a quantum efficiency $\mathrm{QE} = 98.4\%$~\cite{kazemi2026giant}, for which $\gamma_{1} = 1/(4.807 \times 10^{-6}\ \mathrm{s}) = 208$ kHz, so that $\gamma_{1\,\mathrm{ZPL}} = 47$ kHz (see Eq.~\eqref{eq:ZPL_lifetime_definition}). 
For either isotope, we get $g/2 = \sqrt{ \mathcal{C}_{\mathrm{max}} \, (2\kappa) \, \gamma_{1\,\mathrm{ZPL}} / 4 } = (2\pi) \times 78.5$ MHz. 
To estimate the maximal coupling strength, we may back-calculate the dipole moment $d$ from Fermi's golden rule for radiative decay rate, $d = \sqrt{ 3 \pi \gamma_{1,\mathrm{ZPL}} c^3 \epsilon_0 \hbar /(n \omega^3) } = 0.316$ D. This gives $g/2 := | d \cdot \mathcal{E}_{k}|/\hbar = d \sqrt{ \omega / (2 \hbar \epsilon_r \epsilon_0 V) } = (2\pi) \times 253$ MHz for $V = 0.5 (\lambda/n)^3$. This estimate agrees to within a factor of two with an estimated maximal $(g/2)/(2\pi) \sim 400$ MHz from Ref.~\cite{komza2025multiplexed}. 
\par
Table~\ref{tab:cooperativity_estimates} summarizes the dependence of cooperativity (Eq.~\eqref{eq:cooperativity_definition}) on the atom-photon coupling strength $g$, the T center decay rate $\gamma$, and the cavity quality factor $Q$. 
For our device with planar routing, taking $Q = Q_{\mathrm{abs}} = 30.1$k, we expect $2 \kappa/(2\pi) = \omega / (2\pi Q) = 7.5$ GHz. Assuming $(g/2)/(2\pi) = 78.5$ MHz, we get a lifetime-limited cooperativity of $\mathcal{C} = 99.3$. Taking into account a typical dephasing, such that the full-width-half-maximum $2 \gamma_{2}/(2\pi) = 3.0$ GHz~\cite{komza2025multiplexed}, we get $\mathcal{C} \approx 0.0011$. With an improved coupling $(g/2)/(2\pi) = 253$ MHz as well as quality-factor (corresponding to vertical vias) of $Q = 116.7$k, we require a dephasing-limited linewidth of $2 \gamma_{2}/(2\pi) \approx 132$ MHz to achieve $\mathcal{C} = 1$. We note that more recently, quality factors $\simeq 100$k have been achieved for T center-implanted cavities~\cite{johnston2024cavity}, and that resonance-check-conditional linewidths of $2 \gamma_{2}/(2\pi) \approx 110$ MHz have been measured~\cite{bowness2025laser}. 
\begin{center}
\begin{table}
\begin{tabular}{cccc}
\toprule
$(g/2)/(2\pi)$ & $\gamma$ & $Q$ & $\mathcal{C}$
\\ \midrule
78.5 MHz &  208 kHz ($\gamma_{1}$) & 30.1k (planar) & 99.3
\\
78.5 MHz & 3.0 GHz ($2 \gamma_{2}/(2\pi)$) & 30.1k (planar) & $0.0011$
\\
253 MHz (max) & 132 MHz ($2 \gamma_{2}/(2\pi)$) & 116.7k (vertical) & $1$
\\ \bottomrule
\end{tabular}
\caption{
\label{tab:cooperativity_estimates}
\textbf{Cooperativity estimates.}}
\end{table}
\end{center}
\par
Overall, this estimate indicates that metal gate absorption alone does not preclude moderately high-\(Q\) cavities in the proposed geometry. The main limitation to the cooperativity is instead the currently large optical dephasing of T centers. However, the relevant effective optical dephasing rate for a short scattering protocol may be smaller than the linewidth inferred from long-time spectral measurements if a substantial part of the broadening arises from slow spectral diffusion or \(1/f\)-type noise. The lifetime-limited and experimentally broadened linewidths should therefore be viewed as optimistic and pessimistic bounds, respectively.

\section{Model wavefunctions and Hubbard parameters}\label{app:hub}

In this Appendix we summarize how the parameters entering the phenomenological Hubbard model are obtained. 
The bulk defect parameters $\epsilon_{T,b}$ and $U_T$ are extracted directly from the DFT thermodynamic charge-transition levels of Ref.~\cite{dhaliah2022first}, with $U_T$ then kept independent of the interface electric field $F$. 
Separately, the defect wavefunction is modeled by a hydrogenic $2p_z$ ansatz, and its effective charge $Z_{\rm eff}$ is fixed by fitting the DFT density profile, as described in the main text.

We model the localized T center electronic state by a hydrogenic \(2p_z\) orbital centered at \(z=z_T\), with an effective charge \(Z_{\rm eff}\),
\begin{equation}
\psi_T(\mathbf r)
=
\sqrt{\frac{Z_{\rm eff}^5}{2^5 a_0^3 \pi}}\,
\frac{z-z_T}{a_0}\,
e^{
-\frac{Z_{\rm eff}}{2a_0}
\sqrt{\rho^2+(z-z_T)^2}},
\label{eq:psiT_appendix}
\end{equation}
where \(a_0=0.0529~\mathrm{nm}\) is the Bohr radius and \(\rho=\sqrt{x^2+y^2}\).

The parameter \(Z_{\rm eff}\) is  fixed by fitting the spatial profile of the DFT defect wavefunction, as described in the main text. 
The resulting orbital ansatz is then used to evaluate overlap integrals and Coulomb matrix elements involving the T center state. 
By contrast, the onsite interaction \(U_T\) entering the Hubbard model is taken directly from the DFT thermodynamic charge-transition levels and is not inferred from the hydrogenic ansatz. For reference, evaluating the onsite Coulomb integral analytically for the trial orbital above gives \(U_T=1.17431~\mathrm{eV}\) when screened by the silicon dielectric constant, which happens to be close to the DFT-extracted value \(U_T=1.106~\mathrm{eV}\).

\subsection{QD wave function and single-particle energies}

We model the QD electron within an effective-mass envelope description as
\begin{equation}
\psi_D(\mathbf r)
=
\Phi(\rho)\,\chi_F(z)\,\sqrt{2}\cos\!\bigl(k_0 z+\alpha_v\bigr),
\label{eq:psiD_appendix}
\end{equation}
where \(\rho=\sqrt{x^2+y^2}\). The factor \(\cos(k_0 z+\alpha_v)\) accounts for valley interference, with \(k_0\) the Si valley wave vector and \(\alpha_v\) a valley phase, while \(\Phi(\rho)\chi_F(z)\) is the slowly varying envelope.

The lateral confinement is modeled by a Gaussian orbital,
\begin{equation}
\Phi(\rho)
=
\frac{1}{\sqrt{\pi}\,l_R}
\exp\!\left(-\frac{\rho^2}{2l_R^2}\right),
\qquad
l_R=10~\mathrm{nm}.
\label{eq:Phi_appendix}
\end{equation}
For the vertical confinement we use the ground state of a triangular well produced by the interface electric field \(F\),
\begin{equation}
l_F
=
\left(\frac{\hbar^2}{2m_z e F}\right)^{1/3},
\label{eq:lF_appendix}
\end{equation}
and
\begin{equation}
\chi_F(z)
=
\mathcal N_F\,
\mathrm{Ai}\!\left(\frac{z}{l_F}-a_1\right)\Theta(z),
\label{eq:chiF_appendix}
\end{equation}
where \(a_1\simeq 2.338107\) is the first zero of \(\mathrm{Ai}(-a)\), and
\begin{equation}
\mathcal N_F
=
\frac{1}{\sqrt{l_F}\,|\mathrm{Ai}'(-a_1)|}.
\label{eq:NF_appendix}
\end{equation}

Within the Hubbard model of Eq.~\eqref{eq:Hubbard}, we take the QD onsite energy as
\begin{equation}
\epsilon_D(F)=E_1(F)-E_{\mathrm{ho}},
\label{eq:epsD_appendix}
\end{equation}
where
\begin{equation}
E_1(F)=a_1 e F l_F(F)
\label{eq:E1_appendix}
\end{equation}
is the vertical Airy-confinement energy, and
\begin{equation}
E_{\mathrm{ho}}=\frac{\hbar^2}{m_{xy}l_R^2}
\label{eq:Eho_appendix}
\end{equation}
is the lateral confinement contribution for the Gaussian orbital of Eq.~\eqref{eq:Phi_appendix}. The defect onsite energy is written as
\begin{equation}
\epsilon_T(F,z_T)=\epsilon_{T,b}+eF z_T,
\label{eq:epsT_appendix}
\end{equation}
where \(\epsilon_{T,b}\) is the bulk defect level extracted from DFT. The electric field thus enters \(\epsilon_D\) through \(l_F(F)\) and \(\epsilon_T\) through the linear Stark term \(eF z_T\). The corresponding detuning is
\begin{equation}
\Delta(F,z_T)=\epsilon_D(F)-\epsilon_T(F,z_T).
\label{eq:Delta_appendix}
\end{equation}

\subsection{On-site Coulomb interaction \(U_D\)}
To evaluate the on-site Coulomb repulsion of the QD orbital, we introduce the vertical form factor
\begin{equation}
C_F(q)=\int_{-\infty}^{\infty} dz\,\chi_F(z)^2 e^{-iqz}.
\label{eq:CF_def_appendix}
\end{equation}
Using the wave function in Eq.~\eqref{eq:psiD_appendix}, the Fourier transform of the QD density can be written as
\begin{equation}
\begin{split}
\tilde n_D(\mathbf k)=\,
&\exp\!\left(-\frac{l_R^2}{4}k_\perp^2\right)
\Biggl[
C_F(k_z)
+\frac{e^{i2\alpha_v}}{2}C_F(k_z-2k_0)
\\[2pt]
&\hspace{2.8cm}
+\frac{e^{-i2\alpha_v}}{2}C_F(k_z+2k_0)
\Biggr],
\end{split}
\label{eq:nD_fourier_appendix}
\end{equation}
where \(k_\perp^2=k_x^2+k_y^2\).

The on-site QD Coulomb energy is then
\begin{equation}
U_D=
\frac{k_e}{(2\pi)^3}
\int d^3k\,\frac{4\pi}{k^2}\,
\bigl|\tilde n_D(\mathbf k)\bigr|^2.
\label{eq:UD_fourier_appendix}
\end{equation}
with
\begin{equation}
k_e \equiv \frac{e^2}{4\pi\varepsilon_0\varepsilon_{\mathrm{Si}}},
\end{equation}
In cylindrical coordinates \((k_\perp,k_z)\), Eq.~\eqref{eq:UD_fourier_appendix} becomes
\begin{equation}
U_D=
\frac{k_e}{\pi}
\int_0^\infty dk_\perp
\int_{-\infty}^{\infty} dk_z\,
\frac{k_\perp\,|\tilde n_D(k_\perp,k_z)|^2}{k_\perp^2+k_z^2}.
\label{eq:UD_cyl_appendix}
\end{equation}
Equation~\eqref{eq:UD_cyl_appendix} is the expression used for the numerical evaluation of \(U_D\).

\subsection{Finding the tunnelling amplitude}

The model states \(\{|\psi_T\rangle,|\psi_D\rangle\}\) are not exactly orthogonal:
\begin{equation}
s_0 \equiv \langle \psi_T | \psi_D \rangle \neq 0 .
\label{eq:s0_def_appendix}
\end{equation}
The orthonormal basis  used in the Hubbard Hamiltonian \eqref{eq:Hubbard} is obtained by standard L\"owdin orthogonalization,
\begin{align}
|\tilde\psi_T\rangle
&=|\psi_T\rangle-\frac{s_0}{2}|\psi_D\rangle+O(s_0^2),
\nonumber\\
|\tilde\psi_D\rangle
&=|\psi_D\rangle-\frac{s_0}{2}|\psi_T\rangle+O(s_0^2).
\label{eq:lowdin}
\end{align}
Since \(\Phi(\rho)\chi_F(z)\) varies negligibly over the spatial extent of \(\psi_T(\mathbf r)\), the overlap factorizes as
\begin{equation}
\langle \psi_T | \psi_D \rangle
=
\Phi(0)\chi_F(z_T)\sqrt{2}
\int d^3r\,\psi_T(\mathbf r)\cos(k_0 z+\alpha_v) .
\label{eq:S_factored}
\end{equation}
Here we consider the configuration relevant for the SWAP gate, in which the quantum-dot center is directly above the T center, so that the in-plane displacement vanishes and the separation is purely along \(z\). Writing \(z=z_T+z'\), the term proportional to \(\cos(k_0 z_T+\alpha_v)\) vanishes by parity, and one obtains
\begin{equation}
s_0
=
-\,\Phi(0)\chi_F(z_T)\sqrt{2}\,
\sin(k_0 z_T+\alpha_v)\,I_{\sin}(k_0),
\label{eq:S_final}
\end{equation}
with
\begin{equation}
I_{\sin}(k)
\equiv
\int d^3r\,\psi_T(\mathbf r)\sin(k z').
\label{eq:Isin_def}
\end{equation}
For the \(2p_z\) orbital,
\begin{equation}
I_{\sin}(k)
=
\frac{128\sqrt{2\pi}\,a^{5/2}\,k}
{\left(1+4a^2k^2\right)^3},
\qquad
a=\frac{a_0}{Z_{\rm eff}} .
\label{eq:Isin_closed}
\end{equation}

To obtain the noninteracting part of the Hubbard Hamiltonian, we use the microscopic one-body Hamiltonian
\begin{equation}
h(\mathbf r)=
-\frac{\hbar^2}{2m_0}\nabla^2
+V_{\mathrm{cryst}}(\mathbf r)
+V_{\mathrm{gate}}(\mathbf r)
+V_{\mathrm{def}}(\mathbf r-\mathbf r_T),
\label{eq:h_full_def}
\end{equation}
where \(m_0\) is the bare electron mass, \(V_{\mathrm{cryst}}\) is the periodic crystal potential, \(V_{\mathrm{gate}}\) is the electrostatic confinement, and \(V_{\mathrm{def}}\) is the localized T center potential.

Expanding the L\"owdin-orthogonalized matrix elements to first order in the small overlap \(s_0\) gives
\begin{align}
\epsilon_T
&\equiv
\langle \tilde\psi_T|h|\tilde\psi_T\rangle
\simeq
\langle \psi_T|h|\psi_T\rangle,
\\
\epsilon_D
&\equiv
\langle \tilde\psi_D|h|\tilde\psi_D\rangle
\simeq
\langle \psi_D|h|\psi_D\rangle .
\end{align}
For the off-diagonal element,
\begin{align}
t
&\equiv
\langle \tilde\psi_T|h|\tilde\psi_D\rangle
\nonumber\\
&\simeq
\langle \psi_T|h|\psi_D\rangle
-\frac{\epsilon_T+\epsilon_D}{2}\,s_0
\nonumber\\
&=
\frac{\Delta}{2}\,s_0+\langle \psi_T|V_{\mathrm{def}}|\psi_D\rangle.
\label{eq:t_with_Vdef}
\end{align}
Equation~\eqref{eq:t_with_Vdef} is invariant under a global shift \(h\to h+C\). The estimate is valid within a two-orbital description and to first order in the overlap \(s_0\). We verified this approximation in a one-dimensional double well model by comparing it to the tunnel coupling extracted from the avoided crossing gap at resonance. Deviations appear when additional orbital states enter the low energy
subspace.
The second term can also be factorized:
\begin{align}
V_{TD}
&\equiv
\langle \psi_T|V_{\mathrm{def}}|\psi_D\rangle
\nonumber\\
&=
-\,\sqrt{2}\,\Phi(0)\chi_F(z_T)
\sin(k_0 z_T+\alpha_v)
J_{\sin}^{(V)}(k_0).
\label{eq:vtd_factorized}
\end{align}
where
\begin{equation}
J_{\sin}^{(V)}(k)
\equiv
\int d^3r'\,
\psi_T(\mathbf r')\,V_{\mathrm{def}}(r')\,\sin(k z').
\label{eq:JsinV_def}
\end{equation}

For the analytic estimate, we model the long-range part of the defect
potential by a screened attractive Coulomb potential,
\begin{equation}
V_{\mathrm{def}}(r')
=
-\frac{k_e Z_{\mathrm{eff}}}{r'}.
\label{eq:Vdef_coulomb}
\end{equation}
This should be viewed as an effective potential entering the tunnel
matrix element, not as a microscopic core potential. One then finds
\begin{equation}
J_{\sin}^{(V)}(k)
=
-\,16\sqrt{2\pi}\,k_e Z_{\mathrm{eff}}\,a^{3/2}\,
\frac{k}{\left(1+4a^2k^2\right)^2}.
\label{eq:JsinV_closed}
\end{equation}
Therefore
\begin{align}
\langle \psi_T|V_{\mathrm{def}}|\psi_D\rangle
&=
\Phi(0)\chi_F(z_T)\sqrt{2}\,
\sin(k_0 z_T+\alpha_v)
\nonumber\\
&\quad\times
16\sqrt{2\pi}\,k_e Z_{\mathrm{eff}}\,a^{3/2}\,
\frac{k_0}{\left(1+4a^2k_0^2\right)^2}.
\label{eq:VTD_final}
\end{align}

Equations~\eqref{eq:S_final}, \eqref{eq:t_with_Vdef}, and \eqref{eq:VTD_final} provide a compact analytic approximation for the tunnelling matrix element \(t\).

\subsection{Analytical approximation for \(U_{DT}\)}
The direct defect-dot Coulomb interaction in the Hubbard model is
\begin{equation}
U_{DT}
=
k_e
\int d^3r_T\,d^3r_D\,
\frac{n_T(\mathbf r_T)\,n_D(\mathbf r_D)}
{|\mathbf r_T-\mathbf r_D|}.
\label{eq:UTD_start}
\end{equation}
 For the dot density we use
\begin{align}
n_D(\mathbf r_D)
&=
\Phi(\rho_D)^2\,\chi_F(z_D)^2
\nonumber\\
&\quad\times
\bigl[1+\cos(2k_0 z_D+2\alpha_v)\bigr],
\label{eq:nD_split}
\end{align}
where \(\rho_D=\sqrt{x_D^2+y_D^2}\) is the in-plane radial coordinate of the dot electron, and \(z_D\) is its coordinate along the growth direction.
We consider the geometry relevant for the SWAP gate, in which the quantum-dot center is directly above the T center, so that the in-plane displacement vanishes and the separation is purely along \(z\).

Accordingly,
\begin{equation}
U_{DT}=U_{DT}^{(0)}+U_{DT}^{(v)},
\end{equation}
with
\begin{align}
U_{DT}^{(0)}
&=
k_e\!\int d^3r_T\,d^3r_D\,
\frac{n_T(\mathbf r_T)\,\Phi(\rho_D)^2\chi_F(z_D)^2}{|\mathbf r_T-\mathbf r_D|},
\\
U_{DT}^{(v)}
&=
k_e\!\int d^3r_T\,d^3r_D\,
\frac{n_T(\mathbf r_T)\,\Phi(\rho_D)^2\chi_F(z_D)^2}{|\mathbf r_T-\mathbf r_D|}
\nonumber\\
&\qquad\qquad\times
\cos(2k_0 z_D+2\alpha_v).
\end{align}
The valley term \(U_{DT}^{(v)}\) is strongly suppressed by the rapid oscillations of
\(\cos(2k_0 z_D+2\alpha_v)\), while the remaining factors vary only on the much larger confinement scales. Numerically, \(U_{DT}\) is therefore dominated by the smooth contribution,
\begin{equation}
U_{DT}\simeq U_{DT}^{(0)}.
\label{eq:UTD_leading}
\end{equation}

Since the defect density \(n_T(\mathbf r_T)\) is strongly localized around
\(\mathbf r_T^{(0)}=(0,0,z_T)\), whereas the smooth dot potential varies slowly on that scale, we approximate
\begin{equation}
U_{DT}^{(0)}
=
\int d^3r_T\,n_T(\mathbf r_T)\,\phi_D^{(0)}(\mathbf r_T)
\simeq
\phi_D^{(0)}(\mathbf r_T^{(0)}),
\end{equation}
where
\begin{equation}
\phi_D^{(0)}(\mathbf r)
=
k_e\int d^3r_D\,
\frac{\Phi(\rho_D)^2\chi_F(z_D)^2}{|\mathbf r-\mathbf r_D|}.
\end{equation}
Evaluating this at \(\mathbf r=\mathbf r_T^{(0)}\), and using cylindrical coordinates
\(d^3r_D=\rho_D\,d\rho_D\,d\varphi_D\,dz_D\), we obtain
\begin{equation}
U_{DT}(F,z_T)
\simeq
2\pi k_e
\int_0^\infty d\rho_D \int_0^\infty dz_D\,
\frac{\rho_D\,\Phi(\rho_D)^2\chi_F(z_D)^2}
{\sqrt{\rho_D^2+(z_D-z_T)^2}}.
\label{eq:UTD_final}
\end{equation}
Equation~\eqref{eq:UTD_final} is the expression used for the numerical evaluation of \(U_{DT}\).
\section{Effect of the perpendicular electric field on the valley phase}

\label{app:valleyphase_mos}
Here instead of considering an infinite oxide barrier we use a finite one and evaluate the effect of the perpendicular interface electric field on the valley phase of the quantum dot spin qubit. The vertical potential is
\begin{equation}
V_{vert}(z)=
\begin{cases}
U_b, & z<0,\\
|e F| \,z, & z>0,
\end{cases}
\qquad U_b=3~\mathrm{eV}.
\label{eq:U_mos_piecewise}
\end{equation}
Let us consider what happens to the vertical envelope function $\chi_b(z;F)$.
As for the infinite barrier, for $z>0$ (triangular confinement) the bound-state solution is an Airy function,
\begin{equation}
\chi_{b}(z)=\mathcal A\,\mathrm{Ai}\!\left(\frac{z}{\ell_F}-s\right),
\label{eq:chi_Airy}
\end{equation}
while for $z<0$ the wavefunction decays in the barrier as
\begin{equation}
\chi_{\mathrm{b}}(z)=\mathcal B\,e^{\kappa z},
\qquad 
\kappa(F)=\sqrt{\frac{2m_b}{\hbar^2}\bigl(U_b-\varepsilon(F)\bigr)},
\label{eq:chi_barrier}
\end{equation}
where $\varepsilon$ is energy. Following \cite{schenk1997modeling} we take the oxide tunnel mass $m_b=0.42 m_e$.
Matching $\chi$ and $(1/m)\partial_z\chi$ at $z=0$ 
\begin{equation}
\chi_{b}(0^+)=\chi_{\mathrm{b}}(0^-),\qquad
\frac{1}{m_z}\chi'_{\mathrm{b}}(0^+)=\frac{1}{m_b}\chi'_{\mathrm{b}}(0^-),
\label{eq:BDDbc}
\end{equation}
which yields an implicit equation for $s(F)$,
\begin{equation}
\frac{\mathrm{Ai}'(-s)}{\mathrm{Ai}(-s)}=\frac{m_z}{m_b}\,\kappa(F)\,\ell_F,
\qquad
\varepsilon(F)=s(F)\,|eF|\,\ell_F.
\label{eq:quant_s}
\end{equation}
Equations~\eqref{eq:chi_Airy}-\eqref{eq:quant_s} fully specify $\chi_b(z;F)$ (up to normalization) for each electric field.

We define the valley phase as the argument of the $2k_0$ Fourier component of the effective vertical potential weighted by the probability density of the vertical mode:
\begin{align}
\Delta_{\mathrm{val}}(F) &\equiv \int_{-\infty}^{\infty} dz \, V_{\text{vert}}(z) \, |\chi(z;F)|^2 \, e^{-i2k_0 z}, 
\label{eq:valley_energy_gap} \\
\phi_v(F) &\equiv \arg \Delta_{\mathrm{val}}(F).
\label{eq:valley_phase}
\end{align}
\begin{figure}[t!]
    \centering
    \includegraphics[width=8cm]{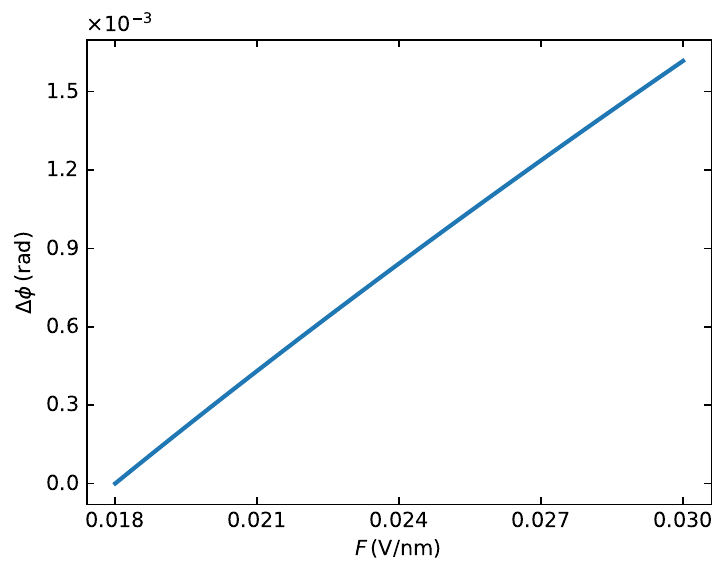}

\caption{Change of the valley phase, $\Delta\phi_v(F)=\phi_v(F)-\phi_v(F_0)$, versus the vertical electric field $F$ for the MOS confinement model. The phase is extracted as $\phi_v(F)=\arg\Delta_{\mathrm{val}}(F)$ with $\Delta_{\mathrm{val}}(F)=\int dz\,V_{\mathrm{vert}}(z)\,|\chi(z;F)|^2 e^{-i2k_0 z}$. The drift of the phase with the electric field is approximately linear and remains at the $10^{-3}\,\mathrm{rad}$ level in this range fields.}

    \label{fig:fidvsJandz}
\end{figure}

The phase and the modulus of $\Delta_{\mathrm{val}}$ are then evaluated numerically using the boundary conditions in Eq.~\eqref{eq:BDDbc}. The modulus varies between $350$ and $600~\mu\mathrm{eV}$ as a function of the electric field, and the valley phase changes only at the level of $10^{-3}$ rad (see Fig.~\ref{fig:fidvsJandz}). Hence, we expect the lines with small exchange interaction in Fig.~\ref{fig:exchange_infidelity_panel} to stay almost horizontal in the absence of any charge impurities nearby.
\bibliography{references}

\end{document}